\pdfoutput=1

\documentclass[pdflatex,sn-nature]{sn-jnl}%

\usepackage{graphicx}%
\usepackage{needspace}%
\usepackage[caption=false,font=footnotesize]{subfig}%
\usepackage{multirow}%
\usepackage{amsmath,amssymb,amsfonts}%
\usepackage{amsthm}%
\usepackage{mathrsfs}%
\usepackage[title]{appendix}%
\usepackage{xcolor}%
\usepackage{todonotes}%
\usepackage{textcomp}%
\usepackage{manyfoot}%
\usepackage{booktabs}%
\usepackage{array}%
\usepackage{algorithm}%
\usepackage{algorithmicx}%
\usepackage{algpseudocode}%
\usepackage{listings}%
\hypersetup{hypertexnames=false}%
\usepackage{cleveref}
\usepackage{xspace}
\crefname{section}{Section}{Sections}
\Crefname{section}{Section}{Sections}
\crefname{subsection}{Section}{Sections}
\Crefname{subsection}{Section}{Sections}
\crefname{subsubsection}{Section}{Sections}
\Crefname{subsubsection}{Section}{Sections}
\crefname{equation}{equation}{equations}
\Crefname{equation}{Equation}{Equations}
\crefname{figure}{Fig.}{Figs.}
\Crefname{figure}{Figure}{Figures}
\crefname{subfigure}{Fig.}{Figs.}
\Crefname{subfigure}{Figure}{Figures}
\crefname{table}{Table}{Tables}
\Crefname{table}{Table}{Tables}

\theoremstyle{thmstyleone}%

\theoremstyle{thmstyletwo}%

\theoremstyle{thmstylethree}%
\newcommand{\paramset}{\theta}
\newcommand{\physdomain}{\Theta}
\newcommand{\modeldomain}{\mathcal{Q}}
\newcommand{\covkernel}{\mathcal{K}}
\newcommand{\modelparam}{s}
\newcommand{\camp}{A^{\star}_v}
\newcommand{\campest}[1][]{\widehat{A}^{\star}_{v\if\relax\detokenize{#1}\relax\else,#1\fi}}
\newcommand{\camppred}[1][]{\widetilde{A}^{\star}_{v\if\relax\detokenize{#1}\relax\else,#1\fi}}
\newcommand{\Sync}{Sync\xspace}
\newcommand{\Async}{Async\xspace}
\newcommand{\campval}[1][j]{A_{#1}^{\mathrm{val}}}
\newcommand{\amp}{A_v}
\newcommand{\len}{\ell}
\newcommand{\dealii}{\texttt{deal.II}}

\begin{document}

\title[Actor-Based Adaptive Reconstruction of Ignition-Threshold Surfaces]
{Actor-Based Adaptive Reconstruction of Ignition-Threshold Surfaces in Excitable
Media using Gaussian Processes}

\author[1]{\fnm{Mohammad Mahdi} \sur{Moayeri}}\email{mahdi.moayeri@usask.ca}

\author[2]{\fnm{Christopher D.} \sur{Marcotte}}\email{christopher.marcotte@durham.ac.uk}

\author*[1]{\fnm{Raymond J.} \sur{Spiteri}}\email{spiteri@cs.usask.ca}

\affil[1]{\orgdiv{Department of Computer Science}, \orgname{University of Saskatchewan}, \orgaddress{\street{110 Science Place}, \city{Saskatoon},
\postcode{S7N 5C9}, \state{Saskatchewan}, \country{Canada}}}

\affil[2]{\orgdiv{Department of Computer Science}, \orgname{Durham University}, \orgaddress{\city{Durham}, \postcode{DH1 3LE}, \country{United Kingdom}}}

\abstract{Localized stimuli in excitable media can initiate
  self-sustaining propagating waves (ignition) or decaying
  responses. We reconstruct threshold surfaces from binary simulation
  outcomes, illustrating our method on a two-component
  FitzHugh--Nagumo reaction--diffusion system. The surface gives the
  critical amplitude as a function of stimulus extent and the
  separation of excitation and recovery timescales. To avoid a dense
  grid of searches, a Gaussian process approximates the surface,
  selects parameter pairs adaptively, and proposes initial amplitude
  brackets. Workers verify each bracket and refine it by bisection,
  using simulations to distinguish ignition from decay. Using the Actor
  Model of concurrent computation, a coordinator assigns searches of
  varying duration to worker actors. The Gaussian-process advisor refits after each
  synchronous batch or as asynchronous searches finish. Both policies
  stop when errors in predictions recorded before threshold estimates
  arrive meet a prescribed tolerance; the coordinator cancels
  unfinished asynchronous searches. For
  circular and finite wave-segment stimuli, relative root-mean-square
  errors against independent numerical reference thresholds range from
  0.27\% to 0.77\%. Early termination of simulations and
  Gaussian-process-informed brackets reduce search costs.  With equal
  worker counts and resources per search, asynchronous scheduling
  reduces mean reconstruction time by 2.4--14.6\% and 6.3--43.5\%,
  respectively, and provides accurate intermediate surfaces earlier.}

\keywords{Excitable media, Ignition threshold, Gaussian process,
Adaptive sampling, Actor Model, Reaction--diffusion systems}

\maketitle

\section{Introduction}
\label{sec:intro}

In an excitable medium, the response to a localized stimulus can
develop into a self-sustaining propagating wave
(ignition) or decay~\cite{Keener2009,IdrisBiktashev2008}. Whether ignition occurs
depends on the amplitude and spatial extent of the stimulus and on the recovery
dynamics of the medium. For a two-component FitzHugh--Nagumo (FHN)
reaction--diffusion system, we seek to reconstruct the critical stimulus
amplitude $\camp(\modelparam,\gamma)$ as a function of stimulus extent
$\modelparam$ and the parameter $\gamma$ governing the separation of excitation
and recovery timescales. Strength--extent and critical-ignition curves describe
the dependence of the threshold on these
quantities~\cite{IdrisBiktashev2008,BezekciEtAl2015,Marcotte2020}. We consider
two stimulus geometries: a circular region and a finite
wave segment.

Computing the threshold at each parameter pair requires a sequence of partial
differential equation (PDE) simulations at different stimulus amplitudes. Both
the number of simulations and their durations vary across the parameter domain.
We therefore seek to reduce the number of parameter pairs at which thresholds
are computed, the cost of computing each threshold, and the time workers spend
idle during parallel execution. Similar computational problems arise in
determining thresholds for the transition from laminar to turbulent
flow~\cite{Skufca2006,Schneider2007} and the ignition of combustible
mixtures~\cite{Chen2011}.

In scalar bistable reaction--diffusion equations, the threshold is associated
with the stable manifold of an
unstable stationary solution, the \emph{critical nucleus}. Idris and
Biktashev~\cite{IdrisBiktashev2008} approximated this manifold by its tangent
space to derive an analytical ignition criterion. Bezekci
et al.~\cite{BezekciEtAl2015} extended the approach to more general excitable
systems using critical solutions and eigenfunctions of the linearized
operators. Bezekci and Biktashev~\cite{Bezekci2017} then used the fast--slow
structure of the FHN system to approximate these quantities.
Marcotte and Biktashev~\cite{Marcotte2020} developed ignition criteria for
slow--fast two-component systems whose critical solution is an unstable
travelling wave.

Bezekci and Kuru~\cite{bezekci_deep_2025} combined physics-informed neural networks,
transfer learning, and inverse parameter estimation to predict threshold
curves for the one-dimensional Zeldovich--Frank--Kamenetsky/Nagumo equation.
Their method incorporates the critical nucleus and prescribed dynamics near
the threshold. For a bistable trigger-wave model with Hill-type
autoactivation driven by a sustained localized stimulus, Schlomann
et al.~\cite{Schlomann2026TriggerWaves} derived a one-dimensional analytical
ignition criterion and computed thresholds in two and three dimensions,
relating them to signalling-network parameters.

Direct threshold searches avoid the need to construct critical
solutions and their eigenspectra. At each parameter pair
$\theta=(\modelparam,\gamma)$, we bracket the threshold with two amplitudes
that yield decay and propagation, respectively, and refine the bracket by
bisection. We need only
classify the outcome at each trial amplitude, so integration can stop
when a numerical criterion for either outcome is met.

To reconstruct the threshold surface without performing searches on a dense
parameter grid, we fit a Gaussian process (GP) to the threshold
estimates~\cite{Sacks1989,RasmussenWilliams2006}. The GP provides both an
approximation to the surface and a measure of uncertainty in that
approximation. Integrated predictive variance and integrated mean-squared
prediction error provide criteria for selecting additional sample
locations~\cite{Sacks1989,ChristenSanso2011}.

Alternatively, one can approximate the boundary between propagation and decay
from individual PDE simulations in the joint space of amplitude, extent, and
timescale separation.
Related sequential methods estimate response contours~\cite{Ranjan2008Contour}
or improve accuracy near a target response level~\cite{Picheny2010TargetRegion}.
Stepwise uncertainty reduction supports estimation of exceedance
probabilities~\cite{Bect2012FailureSUR} and parallel identification of regions
above a target level~\cite{Chevalier2014ParallelSUR}. GP confidence bounds can
also guide sampling and classification~\cite{Gotovos2013LSE}.
Dai and Glotzer~\cite{DaiGlotzer2020PhaseDiagrams} applied GP-guided sample
selection with asynchronous sampling to phase-diagram mapping.

We use the GP in two ways. First, we select additional parameter pairs to
reduce the integrated posterior variance, giving greater weight to regions in
which the fitted log threshold varies rapidly. Second, we use the predicted
threshold and its uncertainty to propose an initial amplitude bracket for
bisection. We call these proposals GP-informed brackets. Direct simulations
test the endpoints and adjust the interval if necessary to obtain a verified
bracket.

Once a parameter pair and an initial bracket have been selected, its
threshold search can proceed independently of other searches. However, the
results of completed searches influence the selection of subsequent parameter
pairs, and unfinished searches may become unnecessary once the stopping
criterion is met. We use the Actor Model of concurrent
computation~\cite{Hewitt1973actor,Agha1986} to manage these interactions.
Worker actors perform threshold searches and communicate their results to a
coordinator actor, which determines what computations are required next. This
organization separates the coordination of searches from Message Passing
Interface (MPI) communication within individual PDE simulations.

Other systems also support adaptive ensembles:
libEnsemble permits model-based cancellation using intermediate output and has
been applied to GP-surrogate training~\cite{Hudson2025libEnsemble}; Colmena uses
cooperative agents that respond to events such as task
completion~\cite{Ward2025Colmena}.
Moayeri et al.~\cite{moayeri2026} used actor-based regridding, bracket updates
from earlier searches, and early termination to compute quenching thresholds.
Here, the GP guides sample placement and supplies informed brackets for
ignition thresholds, and prospective prediction errors govern stopping.

We compare synchronous batches (\Sync) with asynchronous scheduling (\Async).
Synchronous-batch scheduling is a conventional parallel
extension of sequential design~\cite{Ginsbourger2010Parallel,Chevalier2014ParallelSUR}.
We update the GP only after every search in a synchronous batch has
finished, so workers that finish early must wait for the slowest search. Asynchronous
scheduling removes this barrier and can reduce idle time when
evaluation durations vary~\cite{Kandasamy2018ParallelTS,Alvi2019async}.
During ordinary adaptive sampling, the advisor refits the GP as searches
return valid thresholds, and the coordinator can assign searches at new
locations while others continue.

Dang et al.~\cite{Dang2024AsyDSGPR} combine random-feature approximation
with asynchronous stochastic optimization to train GPs on large datasets,
and Helmann et al.~\cite{Helmann2026GPRat} use asynchronous HPX tasks for
GP matrix calculations in GPRat. Both studies use asynchronous execution
within GP regression. Here, asynchronous execution coordinates complete
threshold searches.

An adaptive reconstruction method also requires a criterion for deciding when
no further samples are needed. We assess predictions at additional parameter
pairs by recording each prediction before the corresponding threshold is known.
The resulting prediction errors provide a stopping criterion rather than a
formal error bound. We assess the accuracy of the final reconstructed surface
separately using independently computed reference thresholds.

The method is applicable to other problems in which a scalar control parameter
determines a binary simulation outcome. Our threshold searches assume
monotonicity of the outcome over the prescribed search interval. Identifying
the lowest threshold requires ruling out the desired outcome below the verified
bracket. Early termination of individual simulations requires reliable
numerical criteria for the two outcomes, tested against full-length
simulations. The cost of fitting the GP and selecting new samples must also
remain reasonable relative to the cost of the threshold searches.

We use circular and finite wave-segment stimuli to test reconstruction accuracy,
adaptive sampling, and the computational benefits of early termination,
informed brackets, and asynchronous scheduling.
The geometries differ in
search cost and its variation across the parameter domain, allowing us to examine
when asynchronous scheduling shortens reconstruction and when GP-update costs
limit its benefit.

\Cref{sec:problem} formulates the ignition problem, describes its numerical
discretization, and reviews the Actor Model and Gaussian-process regression.
\Cref{sec:method} develops our method for reconstructing threshold surfaces,
including adaptive sampling, informed bracketing, and the coordination of
concurrent threshold searches. \Cref{sec:results} examines the accuracy and
computational cost of the reconstruction strategies, and \Cref{sec:conclusion}
summarizes our findings and discusses extensions of the method. Supplementary
Section~\ref{app:ignition_checks} examines the monotonicity of ignition with respect to stimulus
amplitude and assesses the numerical criteria used to distinguish propagation
from decay. Supplementary Section~\ref{app:implementation_details} gives implementation details of the GP
fits, acquisition, bracket verification, scheduling, and stopping, and
Supplementary Section~\ref{app:additional_results} gives the detailed validation, sampling, and timing
comparisons underlying \cref{sec:results}.

\section{Methods: problem formulation and preliminaries}
\label{sec:problem}
\label{sec:preliminaries}

We consider ignition in the FHN system for two stimulus geometries: a
circular stimulus of radius $R$ (the radial problem) and a finite wave
segment of length $\len$. For both geometries, we seek the ignition
threshold $\camp(\paramset)$, with $\paramset=(\modelparam,\gamma)$
and $\modelparam=R$ or $\modelparam=\len$, respectively.

\pagebreak[4]
\begin{samepage}
\subsection{FitzHugh--Nagumo model}
\label{subsec:fhn_model}

Let $v(\boldsymbol{x},t)$ denote the fast excitation variable and
$w(\boldsymbol{x},t)$ the slow recovery variable on a spatial domain
$\Omega\subset\mathbb{R}^{2}$. We use the FHN-type
system~\cite{fitzhugh1961impulses}

\begin{align}
 \frac{\partial v}{\partial t}
   &=D_v\nabla^2v+v(1-v)(v-\beta)-w,
   \label{eq:fhn_v}\\
 \frac{\partial w}{\partial t}
   &=D_w\nabla^2w+\gamma(\alpha v-w).
   \label{eq:fhn_w}
\end{align}
\end{samepage}

Following previous studies~\cite{Marcotte2020,Marcotte2024}, we set
$\alpha=0.37$, $\beta=0.131655$, $D_v=1$, and $D_w=0$. In both problems, we
vary the parameter $\gamma>0$, which scales the recovery dynamics relative
to the excitation dynamics. Because $D_w=0$, only $v$ requires a spatial
boundary condition. We impose homogeneous Neumann boundary conditions,

\begin{equation*}
 \boldsymbol{n}\cdot\nabla v=0,
 \qquad \boldsymbol{x}\in\partial\Omega,
\end{equation*}
where $\boldsymbol{n}$ is the outward unit normal.
A localized perturbation either develops into a sustained excitation wave or
decays toward the spatially uniform resting equilibrium $(v,w)=(0,0)$,
depending on the stimulus amplitude and geometry and on $\gamma$.

\subsection{Ignition threshold}
\label{subsec:ignition_threshold}

For a fixed parameter pair $\paramset$, we vary the amplitude $\amp\geq0$
of the initial excitation.
Because sustained propagation on an unbounded domain is an asymptotic property,
we cannot establish it directly by finite-time simulation on a bounded
domain. Instead, we define a numerical oracle for ignition using criteria
appropriate to each stimulus geometry.
\begin{equation}
 \mathcal{I}(\amp;\paramset)=
 \begin{cases}
  1, & \text{if the geometry-specific propagation diagnostics are met},\\
  0, & \text{otherwise}.
 \end{cases}
 \label{eq:ignition_oracle}
\end{equation}

This classification defines the numerical ignition threshold,

\begin{equation}
 \camp(\paramset)
 =
 \inf\left\{
 \amp\geq0:
 \mathcal{I}(\amp;\paramset)=1
 \right\}.
 \label{eq:critical_amplitude}
\end{equation}

At each parameter location, the search assumes that the ignition
outcome is monotone in $\amp$ over the global amplitude interval
(\cref{subsec:direct_threshold}); that is, ignition at one amplitude
implies ignition at every larger amplitude in that interval. For
scalar bistable reaction--diffusion equations, the comparison
principle preserves the ordering of solutions and underlies
sharp-threshold
results~\cite{Zlatos2006,DuMatano2010,Polacik2011,MuratovZhong2013}.
The comparison argument does not extend directly to the FHN system. We
therefore treat monotonicity as a working assumption for the stimulus
families and amplitude intervals studied here. Supplementary
Section~\ref{app:monotonicity_checks} describes the observations made in support of this assumption.

To measure the spatial extent of excitation, we use the activator superlevel set

\begin{equation*}
 E_{v_e}(t)
 =
 \left\{
 \boldsymbol{x}\in\Omega:
 v(\boldsymbol{x},t)>v_e
 \right\},
\end{equation*}
with $v_e=0.3$. The propagation criteria also require a peak value of at
least $0.5$, so that a weak diffusive tail does not qualify as excitation.

\subsection{Radially symmetric circular stimulus}
\label{subsec:radial_stimulus}

We prescribe a radially symmetric stimulus on the disk

\begin{equation*}
 \Omega
 =
 \left\{
 \boldsymbol{x}\in\mathbb{R}^2:
 \lVert\boldsymbol{x}\rVert<H
 \right\}.
\end{equation*}

Radial symmetry reduces~\cref{eq:fhn_v,eq:fhn_w} to one spatial dimension,
$r\in[0,H]$. The Laplacian of a radially symmetric field $f$ is

\begin{equation*}
 \nabla^2f
 =
 \frac{\partial^2f}{\partial r^2}
 +
 \frac{1}{r}\frac{\partial f}{\partial r}.
\end{equation*}
We impose the regularity condition $\partial_r f(0,t)=0$ and prescribe the
initial conditions

\begin{equation}
 v(r,0)
 =
 \frac{\amp}{2}
 \left[
 1-\tanh\bigl(k_r(r-R)\bigr)
 \right],
 \qquad
 w(r,0)=0,
 \label{eq:radial_initial_condition}
\end{equation}
where $k_r=5$, $R$ specifies the stimulus radius, and $\amp$ specifies its
amplitude. We reconstruct the threshold surface over
\begin{equation*}
\physdomain_{\mathrm{rad}}
=
[1.7,25]\times[5\times10^{-4},10^{-2}],
\qquad
(R,\gamma)\in\physdomain_{\mathrm{rad}}.
\end{equation*}
To avoid integrating until the wave approaches the outer boundary, we
define $\mathcal{I}_{\mathrm{rad}}$ by a detector rule evaluated during
integration (\cref{subsec:early_out}). To assess the rule, we also record
the detector diagnostics without stopping integration on propagation.
For simulations that continue to the later, parameter-dependent
observation time, we apply a
reference criterion (\cref{subsec:search_cost}).

The excited-area fraction is

\begin{equation*}
 \phi(t)=\frac{|E_{v_e}(t)|}{\pi H^2},
\end{equation*}
where $|\cdot|$ denotes area.
We set the observation time to
\begin{equation}
 T_R(R,\gamma)
 =
 \eta\frac{H-R}{c_{\mathrm{fast}}(\gamma)},
 \label{eq:radial_observation_time}
\end{equation}
where $\eta=0.9$ and $c_{\mathrm{fast}}(\gamma)$ is the speed of the stable
travelling pulse at timescale separation $\gamma$. The pulse speeds come from
numerical continuation of the one-dimensional pulse solutions in $\gamma$,
with the other FHN parameters fixed. Between continuation points, the speeds
are interpolated linearly and rounded up to the next $10^{-4}$.
The reference criterion at $T_R$ requires a minimum peak value and excited-area
fraction,

\begin{equation}
 \max_{0\leq r\leq H}v(r,T_R)\geq0.5
 \quad\text{and}\quad
 \phi(T_R)\geq10^{-2}.
 \label{eq:radial_oracle}
\end{equation}

We use $H=1500$ and choose $T_R$ to observe the propagating wave before it
interacts with the outer boundary. Boundary-clearance estimates and
measurements at $T_R$ support this choice over the tested parameter and
amplitude ranges (Supplementary Section~\ref{app:radial_boundary_checks}).

\subsection{Two-dimensional wave-segment stimulus}
\label{subsec:wave_segment_stimulus}

We next consider ignition from a finite wave segment of length $\len$.
Because this stimulus is not radially symmetric, we solve the FHN system
directly in two spatial dimensions on the square domain

\begin{equation*}
 \Omega=(-H,H)\times(-H,H),
 \qquad H=100.
\end{equation*}
The stimulus consists of a finite excited band and an adjacent refractory
region behind it, both constructed using the smooth interval indicator

\begin{equation}
 B_k(\chi;a,b)
 =
 \frac{1}{2}
 \left[
 \tanh\bigl(k(\chi-a)\bigr)
 -
 \tanh\bigl(k(\chi-b)\bigr)
 \right].
 \label{eq:smooth_box}
\end{equation}

The initial condition for a segment of length $\len$ is then
\begin{align*}
 v(x,y,0)
   &=
 \amp\,
 B_{k_x}(x;-d,0)
 B_{k_y}\left(y;-\frac{\len}{2},\frac{\len}{2}\right),
 \\
 w(x,y,0)
   &=
 A_w\,
 B_{k_x}(x;-d-d_w,-d)
 B_{k_y}\left(y;-\frac{\len}{2},\frac{\len}{2}\right),
\end{align*}
where the excited band has width $d=5$ and the refractory region has width
$d_w=20$, with $A_w=0.5$ and $k_x=k_y=1$. The refractory region suppresses
backward propagation, while the finite extent in the $y$ direction leaves
two free ends whose evolution depends on the segment length. We reconstruct the
threshold surface over
\begin{equation*}
 \physdomain_{\mathrm{seg}}
 =[5,80]\times[7.5\times10^{-3},1.5\times10^{-2}],
 \qquad (\len,\gamma) \in\physdomain_{\mathrm{seg}}.
\end{equation*}

Because excitation near the ignition threshold can persist for a long time
before decaying (\cref{subsec:search_cost}), its presence at a prescribed
observation time is not sufficient evidence of ignition. Increasing the
observation time also risks interactions with the boundary. We therefore
require excitation to reach a downstream region and to be detectable again
after a prescribed delay. We define the downstream region and its excited
subset by
\begin{equation*}
 \Omega_D
 =
 \left\{
 (x,y)\in\Omega:
 x>x_D
 \right\},
 \qquad
 E_D(t)=E_{v_e}(t)\cap\Omega_D,
 \qquad
 x_D=50.
\end{equation*}

We set the final time to $T=180$ and denote by $\mathcal{T}\subset[0,T]$ the
set of recorded times used by the detector
(\Cref{subsec:numerical_discretization}). The detector crossing time $t_c$ is
\begin{equation}
 t_c
 =
 \min\left\{
 t\in\mathcal{T}:\
 \max_{\boldsymbol{x}\in\Omega_D} v(\boldsymbol{x},t)\geq0.5
 \ \ \text{and}\ \
 |E_D(t)|>1
 \right\},
 \label{eq:detector_crossing}
\end{equation}
with the convention $\min\emptyset=+\infty$.

\begin{samepage}
We also require a peak excitation of at least $0.5$ somewhere in $\Omega$ at
a recorded time at least $\tau_s=5$ time units after $t_c$.
\begin{equation}
 \exists\,t_s\in\mathcal{T}
 \ \ \text{with}\ \
 t_c+\tau_s\leq t_s\leq T:
 \qquad
 \max_{\boldsymbol{x}\in\Omega}
 v(\boldsymbol{x},t_s)
 \geq0.5.
 \label{eq:segment_survival}
\end{equation}
\end{samepage}

The wave-segment oracle is therefore
\begin{equation}
 \mathcal{I}_{\mathrm{seg}}(\amp;\len,\gamma)=1
 \quad\Longleftrightarrow\quad
  t_c<\infty\ \text{and \cref{eq:segment_survival} holds}.
 \label{eq:segment_oracle}
\end{equation}
At the tested parameter locations, calibration runs with different detector
positions and observation times gave identical threshold estimates at the
coarser resolution and with the diagnostic settings used for calibration
(Supplementary Section~\ref{app:wave_segment_checks}).

\subsection{Numerical discretization}
\label{subsec:numerical_discretization}

We discretize both problems with continuous quadratic finite elements and
adaptive mesh refinement in \dealii~9.6.0~\cite{dealii}. The radial problem
uses the one-dimensional weak form with weight $r$. The wave-segment problem
is discretized on the two-dimensional square, with p4est~2.8.6~\cite{Burstedde2011}
distributing the mesh across MPI ranks. The uniform base meshes have 64
cells on $[0,H]$ for the radial problem and $32\times32$ cells for the wave
segment, with cell sizes $h_0=23.4$ and $6.25$, respectively. Up to seven
additional refinement levels in the radial problem and four in the wave
segment give finest cell sizes of $0.18$ and $0.39$, respectively.

To resolve the initial stimulus, we refine the stimulus region to the finest
level before interpolating the initial condition. For the radial problem,
this region is $r\leq R+6/k_r+h_0$. For the wave segment, it is the
rectangle $[-d-d_w,0]\times[-\len/2,\len/2]$ containing the excited band and
refractory region, enlarged by $6/k_x+h_0$ in $x$ and $6/k_y+h_0$ in $y$.
The margins $6/k$ cover the tanh transitions
in~\cref{eq:radial_initial_condition,eq:smooth_box}, and $h_0$ adds one base
cell.

During integration, we adapt the mesh at the first accepted step at or after
each multiple of $2.5$ time units, corresponding to 50 steps at the maximum
time step. The Kelly error indicator~\cite{Kelly1983}, applied to $v$,
identifies cells for refinement and coarsening. The cells marked for refinement
together carry the largest $30\%$ of the estimated error; those marked for
coarsening carry the smallest $5\%$. Cell levels remain between the base and
finest levels. At each mesh adaptation, we transfer the solution to the new
mesh and restart time integration.

We integrate the semidiscrete systems with the variable-step, second-order
backward differentiation formula (BDF) method in PETSc~3.21.6~\cite{PETSc},
using its basic step-size controller. The absolute and relative
tolerances are set to
$10^{-4}$ and $10^{-3}$, respectively. Both the initial and maximum time
steps are $0.05$. Newton's method with a backtracking line search solves
each implicit step, with the Jacobian assembled at every iteration.
The PETSc default Newton tolerances of $10^{-8}$ are used for both the relative
residual and step, with at most 50 iterations. Each Newton correction is
computed by the generalized minimal residual method (GMRES) with restart
length 30 to a relative residual of $10^{-8}$. We use the BoomerAMG algebraic
multigrid method~\cite{HensonYang2002} in hypre~2.31.0 as the preconditioner,
with the default parameters of \dealii. These settings are the same for all
production simulations of each problem.

In both problems, we record diagnostics
at the initial time, every 20 accepted time steps, and at the final step if
it has not already been recorded. The detector uses recorded times at or
after $t=0.5$, which define the set $\mathcal{T}$.

We check for propagation or decay during each PDE simulation and terminate
integration when one of the criteria in \cref{subsec:early_out} is met.

\subsection{The Actor Model}
\label{sec:actor_model}

We use the Actor Model to coordinate concurrent threshold searches
independently of the parallelism within individual PDE simulations.
The Actor Model organizes a program into independent computational
agents, called \emph{actors}, that communicate through asynchronous
messages~\cite{Hewitt1973actor,Agha1986}. Each actor maintains its own
state and processes messages according to its current behaviour. In
response to a message, an actor can send messages (\emph{send}),
create actors (\emph{create}), or change its subsequent behaviour
(\emph{become}).

The Actor Model runtime maps actors to execution resources and
delivers their messages, allowing the computation to be organized
independently of operating-system threads, processes, or MPI ranks.
Actor-based methods have been applied in several
scientific-computing
domains~\cite{klenk2024actors,Klenk2024pp,moayeri2026,bonab2025swactors}
and in stateful workflows on heterogeneous and federated
resources~\cite{kamatar2026academy}.

The actor-based implementation uses the C++ Actor Framework
(CAF)~\cite{Charousset2016caf}, which provides actor addressing,
asynchronous messaging, and lifecycle monitoring.
Worker actors perform threshold searches, while
a coordinator assigns searches and collects the results.
\Cref{sec:method} describes their organization and the scheduling
policies.

\subsection{Gaussian-process regression}
\label{sec:gp_regression}

We use GP regression to approximate the threshold surface from computed
threshold estimates and to quantify uncertainty in the
approximation~\cite{Sacks1989,RasmussenWilliams2006}. Let
$g:\mathcal{X}\rightarrow\mathbb{R}$ denote an unknown response on
$\mathcal{X}\subset\mathbb{R}^{p}$ and place a GP prior on $g$, written as
\begin{equation*}
 g\sim\mathrm{GP}(m,\covkernel),
\end{equation*}
where $m$ is the mean function and $\covkernel$ is a positive-definite covariance kernel.

For observations $\mathcal{G}_n=\{(\boldsymbol{x}_i,y_i)\}_{i=1}^{n}$, we assume
\begin{equation*}
 y_i=g(\boldsymbol{x}_i)+\epsilon_i,
 \qquad
 \epsilon_i\sim\mathcal{N}(0,\sigma_i^2),
\end{equation*}
where the observation errors $\epsilon_1,\ldots,\epsilon_n$ are mutually
independent and independent of the latent Gaussian process $g$. We write
$\boldsymbol{y}=(y_1,\ldots,y_n)^{\mathsf T}$ for the observation vector
and define the covariance entries
$K_{ij}=\covkernel(\boldsymbol{x}_i,\boldsymbol{x}_j)$, the observation-noise covariance
$\boldsymbol{\Sigma}=\operatorname{diag}(\sigma_1^2,\ldots,\sigma_n^2)$,
and the total covariance $\boldsymbol{C}=\boldsymbol{K}+\boldsymbol{\Sigma}$.
The vector of covariances between the observations and a prediction location is
\[
\boldsymbol{k}_{\boldsymbol{x}}
=(\covkernel(\boldsymbol{x}_1,\boldsymbol{x}),\ldots,\covkernel(\boldsymbol{x}_n,\boldsymbol{x}))^{\mathsf T}.
\]
Conditioning the GP on $\mathcal{G}_n$ gives the posterior mean
\begin{equation*}
 \mu_n(\boldsymbol{x})
 =
 m(\boldsymbol{x})
 +
 \boldsymbol{k}_{\boldsymbol{x}}^{\mathsf T}
 \boldsymbol{C}^{-1}
 \left(
 \boldsymbol{y}-\boldsymbol{m}_{X}
 \right),
\end{equation*}
and posterior covariance
\begin{equation*}
 \covkernel_n(\boldsymbol{x},\boldsymbol{x}')
 =
 \covkernel(\boldsymbol{x},\boldsymbol{x}')
 -
 \boldsymbol{k}_{\boldsymbol{x}}^{\mathsf T}
 \boldsymbol{C}^{-1}
 \boldsymbol{k}_{\boldsymbol{x}'},
\end{equation*}
where $\boldsymbol{m}_{X}=(m(\boldsymbol{x}_1),\ldots,m(\boldsymbol{x}_n))^{\mathsf T}$.

The latent posterior variance,
$\sigma_n^2(\boldsymbol{x})=\covkernel_n(\boldsymbol{x},\boldsymbol{x})$,
guides adaptive sampling and determines the relative posterior interval
half-widths used in stopping diagnostics.
It differs from the predictive variance of a future noisy observation,
which would also include the observation-noise variance.

Here, we use a Mat\'ern-$5/2$ covariance kernel,
\begin{equation}
 \covkernel(\boldsymbol{x},\boldsymbol{x}')
 =
 \sigma_f^2
 \left(
 1+\sqrt{5}\,d+\frac{5}{3}d^2
 \right)
 \exp(-\sqrt{5}\,d),
 \label{eq:matern52}
\end{equation}
where
\begin{equation*}
 d
 =
 \left[
 \sum_{j=1}^{p}
 \frac{(x_j-x'_j)^2}{\lambda_j^2}
 \right]^{1/2},
\end{equation*}
$\sigma_f^2$ is the signal variance, and $\lambda_j$ is the length scale
in input dimension $j$. These hyperparameters are commonly estimated by
maximizing the marginal likelihood~\cite{RasmussenWilliams2006}.
\Cref{sec:method} describes the GP fit and its use in reconstructing the threshold.

\section{Methods: threshold-surface reconstruction}
\label{sec:method}

\subsection{Method overview}
\label{subsec:framework_overview}

We seek an approximation to the numerical ignition threshold
$\camp(\modelparam,\gamma)$ over the parameter domain
\begin{equation*}
 \paramset=(\modelparam,\gamma)\in
 \physdomain=[s_{\min},s_{\max}]
 \times[\gamma_{\min},\gamma_{\max}],
\end{equation*}
for each geometry, using its parameter bounds and numerical oracle
(\cref{eq:ignition_oracle}). Both GP models have input dimension $p=2$.

A \emph{PDE simulation} classifies one trial amplitude at a single parameter
pair. A \emph{sample} is a parameter location selected for evaluation, and a
\emph{threshold search} verifies and bisects an amplitude bracket there
(\cref{subsec:direct_threshold}). A converged search at $\paramset_i$ yields a
threshold estimate $\campest[i]$ and bracket half-width $h_i$. An
\emph{observation} in a GP fit is the triple consisting of the parameter
pair, threshold estimate, and bracket half-width.
Some cancelled searches yield admissible coarse estimates.
\Cref{subsubsec:termination} specifies when these estimates enter the
final GP fit.
The reported sample counts include only converged searches. A \emph{run}
comprises the searches and GP updates needed to reconstruct one surface.
For a fit incorporating $n$ observations, the dataset is
\begin{equation*}
 \mathcal{D}_{n}
 =
 \left\{
 \left(
 \paramset_i,
 \campest[i],
 h_i
 \right):
 i=1,\ldots,n
 \right\}.
\end{equation*}

We begin by computing thresholds at a prescribed initial design and
fit a GP to the estimates available. The GP guides the choice of
locations for further searches and, in informed runs, proposes initial
amplitude brackets. As new estimates become available, we update the
GP and use its diagnostics to decide when to test predictions at
additional space-filling locations, called \emph{probes}. Prediction
errors at those locations govern stopping, subject to limits on
searches and GP updates (\cref{subsec:stopping_criterion}). Once the
stopping decision is made, the run returns the final surface as
described in \cref{subsubsec:termination}.

\begin{figure}[!htbp]
\centering
\includegraphics[width=0.98\textwidth]{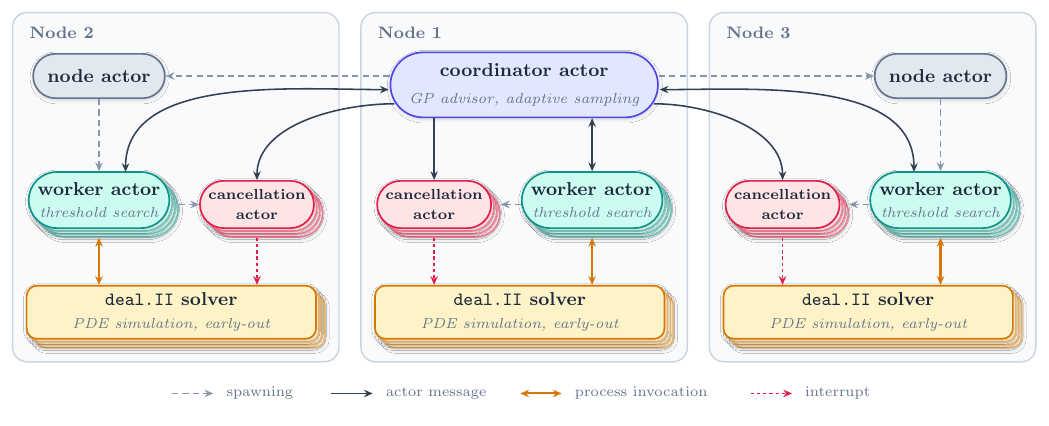}
\caption{Actor organization of the framework. Stacks represent multiple
workers on a node, each with its own cancellation actor and solver process.
The coordinator assigns parameter pairs $\paramset=(\modelparam,\gamma)$
and initial brackets to idle workers. A Python process, the GP
advisor, performs GP fitting and adaptive-design calculations. Each worker
verifies the bracket and carries out bisection by calling the
reaction--diffusion solver at each trial amplitude. The solver checks for
propagation or decay and stops when an early-out criterion is met.
While a simulation is running, the worker's cancellation
actor can receive a stop request from the coordinator and interrupt the
solver process. Node actors spawn workers on remote nodes.}
\label{fig:actor_framework}
\end{figure}

\Cref{fig:actor_framework} shows how actor messages coordinate searches
across nodes while worker actors invoke separate solver processes. In both
scheduling policies, the coordinator assigns parameter pairs and initial
brackets to workers and tracks queued, active, and completed searches.
Under \Sync, the coordinator
requests a GP update after all searches in a batch have finished, whereas
under \Async, it can request an update and dispatch new searches while
other searches are still running. A persistent Python process (the GP
advisor) fits the GP and computes diagnostics and acquisition values.
Each worker verifies and refines its bracket using the \dealii-based
reaction--diffusion solver to classify successive trial amplitudes. The
computational \emph{layout} is determined by the number of workers per
node and the number of MPI ranks per simulation (\cref{sec:results}).

\subsection{Direct threshold search}
\label{subsec:direct_threshold}

We prescribe the global amplitude interval to be
$[A_v^{\min},A_v^{\max}]=[0,5]$ for both problems. At a fixed
$\paramset$, the first task is to verify that the endpoints of
an amplitude bracket give opposite outcomes under the numerical oracle:
\begin{equation}
 \mathcal{I}(A_v^-;\paramset)=0,
 \qquad
 \mathcal{I}(A_v^+;\paramset)=1.
 \label{eq:verified_threshold_bracket}
\end{equation}
The upper endpoint supplies an igniting amplitude. For the bracket to
contain the infimum in~\cref{eq:critical_amplitude}, there must also be
no igniting amplitude below $A_v^-$. This condition is both necessary and
sufficient for
\begin{equation}
 A_v^-\leq\camp(\paramset)\leq A_v^+.
 \label{eq:threshold_bracket}
\end{equation}
The endpoint tests alone do not check smaller amplitudes, and bisection
does not sample below the verified lower endpoint. Without monotonicity,
bisection can preserve opposite endpoint outcomes while approaching a
transition above the critical amplitude. Under the working assumption in
\cref{subsec:ignition_threshold}, a non-igniting lower endpoint rules out
ignition at any smaller amplitude in the global amplitude interval.
Monotonicity above $A_v^+$ is unnecessary for the bound.
Under this assumption, both global-bracket and informed searches
approximate the same infimum, and every bisection bracket satisfies
\cref{eq:threshold_bracket}. The final brackets from global-bracket and
informed searches overlapped at all locations tested by both methods
(Supplementary Section~\ref{app:monotonicity_checks}).

A global bracket starts from these bounds.
An informed search starts from GP-proposed endpoints
and can fall back to the global bounds
(\cref{subsec:surrogate_informed_bracketing}). If the worker cannot verify
a bracket within the global amplitude interval, it reports that no
threshold was found there and supplies no GP observation.

Each bisection trial replaces the endpoint with the same outcome as the
midpoint. We refine the verified bracket until
\begin{equation}
 A_v^+-A_v^-<
 \max\left\{
 \varepsilon_{\mathrm{abs}},
 \varepsilon_{\mathrm{rel}}
 \frac{A_v^-+A_v^+}{2}
 \right\}.
 \label{eq:bisection_stopping}
\end{equation}
We use $\varepsilon_{\mathrm{rel}}=10^{-2}$ and
$\varepsilon_{\mathrm{abs}}=10^{-4}$ in every experiment.

The midpoint is the threshold estimate,
\begin{equation*}
 \campest(\paramset)
 =
 \frac{A_v^-+A_v^+}{2},
\end{equation*}
and the half-width gives its resolution,
\begin{equation*}
 h(\paramset)
 =
 \frac{A_v^+-A_v^-}{2}.
\end{equation*}
\Cref{eq:threshold_bracket} then gives
\begin{equation*}
 \left|
 \campest(\paramset)-\camp(\paramset)
 \right|
 \leq h(\paramset).
\end{equation*}
The bound concerns the search error relative to the numerical oracle.
It excludes PDE discretization, finite-domain, and finite-time errors.
We use the half-width to set the working observation variance for GP
regression (\cref{subsec:threshold_surrogate}).

\subsection{Early termination of PDE simulations}
\label{subsec:early_out}

Bisection requires the ignition outcome at each trial amplitude.
The recorded diagnostics at times $\mathcal{T}$ can establish that
outcome before the prescribed observation time. We stop the integration
when an enabled propagation or non-ignition criterion is met (\emph{early-out}).

For the wave segment, a downstream crossing and the later detection
complete the numerical ignition criterion in \cref{eq:segment_oracle}.
With the \emph{propagation criterion} enabled for early-out, we stop and
return $\mathcal{I}=1$ as soon as a recorded time $t_s$ satisfies
\cref{eq:segment_survival}. Further
integration cannot change that outcome under the numerical oracle.

For the radial problem, the propagation criterion tests whether an expanding
ring remains excited well beyond the initial stimulus. Because the
curvature opposing expansion decreases as $1/r$, we check that the
excited area is maintained as the ring advances. We put the detector at
$r_D=R+\Delta$ with $\Delta=40$ and obtain $t_c$ from
\cref{eq:detector_crossing} with $\Omega_D=\{r>r_D\}$. We stop at the first
$t_s\in\mathcal{T}$ with $t_s\geq t_c+\tau_s$ for which the peak of $v$
beyond $r_D$ is at least $0.5$, the excited area $|E_{v_e}|$ is at least its
value at the start of $[t_s-\tau_s,t_s]$ and that area has not decreased
by more than $2\%$ between any consecutive recorded times in the window.
This rule defines the radial oracle
$\mathcal{I}_{\mathrm{rad}}(\amp;R,\gamma)=1$ if and only if the three
conditions hold at some recorded time $t_s\leq T_R$. We assess the rule
against the later reference criterion in \cref{eq:radial_oracle}.

The \emph{non-ignition criterion} uses sustained low excitation as
evidence of decay. We use an excitation threshold $v_n=0.05$ and an
observation window of length $\tau_n=10$. With this criterion enabled
for early-out, we stop and return $\mathcal{I}=0$ at a recorded time $t_n$
if, for some $t_b\in\mathcal{T}$ with
$t_n-t_b\geq\tau_n$,
\begin{equation*}
 \max_{\boldsymbol{x}\in\Omega}v(\boldsymbol{x},t)<v_n
 \quad\text{for all } t\in\mathcal{T}\cap[t_b,t_n].
\end{equation*}
The timer starts at the first below-threshold diagnostic and resets
whenever the threshold is reached or exceeded.

At a spatial maximum of $v$, the Laplacian is nonpositive, and
the cubic reaction term in \cref{eq:fhn_v} is negative for $0<v<\beta$.
The maximum can increase only if $w$ at the maximizer is smaller than
that reaction term, which equals $-0.0039$ at $v=v_n$. The window of
length $\tau_n$ guards against transient minima during stimulus collapse.

Negative values of $w$ can weaken this argument. In the radial tests,
the measured values of $w$ limited any rebound of the maximum of $v$ to
below $v_n$. The argument did not exclude an upward crossing in one
wave-segment test, although the maximum stayed below $v_n$ in all tested
non-igniting cases. Supplementary Section~\ref{app:non_ignition_checks} presents numerical
evidence in support of the non-ignition criterion.

Ignition classifications agreed in the paired tests that varied which
early-out criteria were enabled (\cref{subsec:search_cost}). In radial
simulations run to $T_R$ with the propagation detector recording diagnostics
only, the igniting waves satisfied the reference criterion before
interacting with the boundary (Supplementary
Section~\ref{app:radial_boundary_checks}). Every radial simulation in the final runs met an early-out
criterion before $T_R$.

\subsection{Gaussian-process reconstruction and adaptive sampling}
\label{subsec:threshold_surrogate}

We model the log of the numerical ignition threshold with a GP,
\begin{equation*}
 z(\paramset)
 =
 \log \camp(\modelparam,\gamma),
\end{equation*}
because differences on this scale represent multiplicative errors in
amplitude and the resulting amplitude predictions are positive.

\subsubsection{Fitting the threshold data}
\label{subsubsec:gp_fitting}

For GP regression, we use the logarithms of the computed threshold
estimates, $z_i=\log\campest[i]$. We assign each a working observation
variance $\sigma_i^2$ based on its bracket half-width $h_i$, with
standard deviation
\begin{equation}
 \sigma_i
 =
 \max\left\{
 \frac{h_i}{\campest[i]},
 \sigma_0
 \right\},
 \label{eq:gp_observation_noise}
\end{equation}
where $h_i/\campest[i]$ approximates the half-width on the log scale.
The floor $\sigma_0=3\times10^{-3}$ prevents narrow brackets from being
assigned unrealistically small variances. In the Gaussian observation
model, these variances are prescribed separately for each observation
and remain fixed during GP fitting. They reflect the resolution of the
threshold searches, not errors arising from PDE discretization or other
sources.

For the observations in each fit, let $m_z$ be the mean of the $z_i$, and let
$\sigma_z$ be their sample standard deviation, computed with divisor
$n-1$. If the standard deviation is below $10^{-8}$, we use
$\sigma_z=1$. We fit to $\bar z_i=(z_i-m_z)/\sigma_z$ with fixed
observation variances $\sigma_i^2/\sigma_z^2$.

The kernel operates on transformed coordinates. For each physical
parameter $\theta_j$, with $\theta_1=\modelparam$ and $\theta_2=\gamma$,
we choose a linear or logarithmic representation,
\begin{equation*}
 q_j(\theta_j)
 \in
 \left\{
 \theta_j,\log\theta_j
 \right\},
 \qquad
 j=1,2.
\end{equation*}
We normalize that coordinate using its transformed bounds,
\begin{equation*}
 u_j(\theta_j)
 =
 \frac{
 q_j(\theta_j)-q_j(\theta_{j,\min})
 }{
 q_j(\theta_{j,\max})-q_j(\theta_{j,\min})
 },
 \qquad
 u_j\in[0,1].
\end{equation*}
The normalized coordinates $\boldsymbol{u}=(u_1,u_2)$ define the domain
$\modeldomain=[0,1]^2$, over which we perform adaptive sampling and assess
posterior uncertainty. To allow the effective length scale of the
covariance kernel to vary over $\modeldomain$, we consider a further
transformation of each coordinate. We follow the input-warping approach
of Snoek et al.~\cite{Snoek2014InputWarping}, using the Kumaraswamy
cumulative distribution function (CDF) in place of their Beta CDF,
\begin{equation*}
 \xi_j
 =
 W_j(u_j)
 =
 1-\left(1-u_j^{a_j}\right)^{b_j},
 \qquad
 a_j,b_j>0.
\end{equation*}
With $\xi_j=u_j$ in the unwarped case, the kernel coordinates are
\begin{equation*}
 \boldsymbol{\xi}(\paramset)
 =
 \left(
 \xi_1(\modelparam),
 \xi_2(\gamma)
 \right).
\end{equation*}
We apply the Mat\'ern-$5/2$ kernel in~\cref{eq:matern52} in
$\boldsymbol{\xi}$-space, with a constant mean and separate length scales
$\lambda_1$ and $\lambda_2$ through automatic relevance determination
(ARD). The kernel is stationary in these coordinates.

We use BoTorch~0.11.1~\cite{botorch} and GPyTorch~1.11~\cite{gpytorch}
for GP regression. We estimate the constant mean and covariance
parameters, together with the parameters of the Kumaraswamy
transformation when used, by maximizing the sum of the log marginal
likelihood and the log prior densities. Supplementary Section~\ref{app:gp_fitting}
gives the priors, initialization, and fitting and reuse rules.

We select among the four linear and logarithmic coordinate pairs by mean
leave-one-out (LOO) log predictive density once eight observations are
available. Supplementary Section~\ref{app:gp_fitting} gives the initialization rule for
fewer observations. For a fitted
model, $\bar{\boldsymbol z}$ is the vector of standardized observations
and $\boldsymbol C$ is their fitted covariance matrix, with the prescribed
observation variances $\sigma_i^2/\sigma_z^2$ added to the diagonal.

Let $\boldsymbol P=\boldsymbol C^{-1}$, let $m$ be the fitted constant
mean, and let $\boldsymbol{1}\in\mathbb{R}^n$ denote the vector of ones.
We define
\begin{equation*}
 \boldsymbol{m}
 =
 m\boldsymbol{1},
 \qquad
 \boldsymbol{\alpha}
 =
 \boldsymbol{P}
 \left(
 \bar{\boldsymbol z}-\boldsymbol{m}
 \right).
\end{equation*}
Let $P_{ii}$ be the $i$th diagonal entry of $\boldsymbol P$ and
$\alpha_i$ the $i$th component of $\boldsymbol{\alpha}$. Let
$\mathcal{D}_{n,-i}$ be $\mathcal{D}_n$ with its $i$th observation
omitted. We hold the GP hyperparameters and observation standardization
fixed at their full-fit values. The LOO identities of Rasmussen and
Williams~\cite{RasmussenWilliams2006} give the log predictive density
of $\bar z_i$ given the remaining observations,
\begin{equation}
 \log p
 \left(
 \bar z_i
 \mid
 \mathcal{D}_{n,-i}
 \right)
 =
 \frac{1}{2}\log P_{ii}
 -
 \frac{\alpha_i^2}{2P_{ii}}
 -
 \frac{1}{2}\log(2\pi).
 \label{eq:loo_log_probability}
\end{equation}
We retain the coordinate pair with the largest mean LOO score and, from
16 observations onward, retain its warped version only if it improves
that score. The scheduling policy determines when we reconsider the
representation (\cref{subsec:scheduler_execution}). All final surfaces
in \cref{sec:results} use logarithmic $\modelparam$, linear $\gamma$,
and a learned input warp.

For prediction, we undo the output standardization. With $n$ observations,
let $\mu_n(\paramset)$ and $\sigma_n(\paramset)$ denote the posterior mean
and latent posterior standard deviation in log-threshold units. The
posterior median in amplitude units is
\begin{equation*}
 \camppred(\paramset)
 =
 \exp\bigl(\mu_n(\paramset)\bigr),
\end{equation*}
with pointwise $95\%$ posterior interval
\begin{equation*}
 \left[
 \exp\bigl(\mu_n(\paramset)-1.96\sigma_n(\paramset)\bigr),
 \exp\bigl(\mu_n(\paramset)+1.96\sigma_n(\paramset)\bigr)
 \right].
\end{equation*}
These intervals are conditional on the selected input representation,
fitted hyperparameters, and specified observation variances.

\subsubsection{Initial design}

The initial design includes the four
corners and, when at least eight locations are requested, the four edge
midpoints in normalized design coordinates. We generate candidate
locations from a Halton sequence and successively select the candidate
farthest from its nearest previously selected location.

Because the input representation is not yet known at this stage, we map
a normalized design coordinate $t\in[0,1]$ to a physical interval $[a,b]$
through the geometric mean of the linear and logarithmic mappings,
\begin{equation*}
 S_{\mathrm{blend}}(t)
 =
 \sqrt{
 \left[a+t(b-a)\right]
 \left[a\left(\frac{b}{a}\right)^t\right]
 }.
\end{equation*}
We use $S_{\mathrm{blend}}$ for both inputs, placing more points near the
lower bound than linear spacing and fewer than logarithmic spacing.
The radial and wave-segment problems use 20 and 16 initial locations,
respectively, with the same initial design for both \Sync and \Async.

\subsubsection{Adaptive sample selection}
\label{subsec:adaptive_sample_selection}

We select new parameter locations to reduce the integrated posterior
variance of the log threshold, accounting for searches already in
progress or queued for execution. Let $\mathcal{P}$ contain the locations
of these pending searches. As in batch-sequential stepwise uncertainty
reduction~\cite{Chevalier2014ParallelSUR}, we condition the posterior
covariance on hypothetical observations at those locations. With the GP
hyperparameters fixed, the covariance update needs only their locations
and prescribed observation variances. We evaluate it without assigning
responses or adding observations to $\mathcal{D}_n$.

The acquisition criterion follows variance-based sequential design for
computer experiments~\cite{Sacks1989,ChristenSanso2011}. We integrate over
the normalized, unwarped domain $\modeldomain$. We express the posterior
covariance as a function of the normalized coordinates, evaluating the
kernel at the corresponding transformed coordinates. Let
$\covkernel_{n,\mathcal{P}}$ denote this covariance kernel conditional on
the $n$ observations in the fit and the hypothetical observations at the
locations in $\mathcal{P}$. We express the covariance in log-threshold
units. The acquisition value is
\begin{equation}
 a_n(\boldsymbol{u};\mathcal{P})
 =
 \int_{\modeldomain}
 \left[
 \covkernel_{n,\mathcal{P}}(\boldsymbol{v},\boldsymbol{v})
 -
 \covkernel_{n,\mathcal{P}\cup\{\boldsymbol{u}\}}
 (\boldsymbol{v},\boldsymbol{v})
 \right]
 \rho_n(\boldsymbol{v})
 \,\mathrm{d}\boldsymbol{v}.
 \label{eq:nipv_acquisition}
\end{equation}

For a candidate $\boldsymbol{u}$ with assumed observation variance
$\bar{\sigma}^2$, the reduction at $\boldsymbol{v}$ is
\begin{equation}
 \covkernel_{n,\mathcal{P}}(\boldsymbol{v},\boldsymbol{v})
 -
 \covkernel_{n,\mathcal{P}\cup\{\boldsymbol{u}\}}(\boldsymbol{v},\boldsymbol{v})
 =
 \frac{
 \covkernel_{n,\mathcal{P}}
 (\boldsymbol{v},\boldsymbol{u})^2
 }{
 \covkernel_{n,\mathcal{P}}
 (\boldsymbol{u},\boldsymbol{u})
 +
 \bar{\sigma}^2
 }.
 \label{eq:nipv_integrand}
\end{equation}
On the unstandardized log-threshold scale of \cref{eq:nipv_integrand},
$\bar{\sigma}^2$ is the mean of the fixed observation variances $\sigma_i^2$.
The analytic implementation conditions using covariances of the
standardized log threshold and the mean of $\sigma_i^2/\sigma_z^2$
for pending and proposed searches. It multiplies the conditional
variances by $\sigma_z^2$ before averaging them to score candidates.
When a search finishes, its midpoint and bracket half-width determine
its own observation variance through \cref{eq:gp_observation_noise}.

To cover the domain while refining where the surface changes rapidly,
we combine a uniform density with a contribution proportional to the
gradient magnitude of the log-threshold posterior mean $\mu_n$:
\begin{equation}
 \rho_n(\boldsymbol{v})
 =
 (1-\omega)
 +
 \omega
 \frac{
 \left\|
 \nabla_{\boldsymbol{v}}
 \mu_n(\boldsymbol{v})
 \right\|_2\rule[-4pt]{0pt}{4pt}
 }{
 \displaystyle
 \int_{\modeldomain}
 \left\|
 \nabla_{\boldsymbol{w}}
 \mu_n(\boldsymbol{w})
 \right\|_2
 \,\mathrm{d}\boldsymbol{w}
 },
 \qquad
 0\leq\omega\leq1.
 \label{eq:variation_density}
\end{equation}
We use a uniform density if the gradient contribution vanishes.
All reported experiments use $\omega=0.5$, giving equal weight to
coverage and gradient-based refinement.

We evaluate the acquisition criterion using 1024 quadrature points sampled
to represent $\rho_n$ (Supplementary Section~\ref{app:acquisition_settings}).

From a separate Sobol-based candidate set, we form $\mathcal C$ by enforcing
a minimum Euclidean separation of $0.01$ in $\modeldomain$ from attempted,
pending, and already selected locations. We prefer greater separation in
fitted length-scale units when feasible (Supplementary Section~\ref{app:acquisition_settings}).

We choose the next location by maximizing the acquisition over $\mathcal C$:
\begin{equation}
 \boldsymbol{u}_{\mathrm{next}}
 =
 \arg\max_{\boldsymbol{u}\in\mathcal{C}}
 a_n(\boldsymbol{u};\mathcal{P}).
 \label{eq:adaptive_selection}
\end{equation}
We use the subscript $\mathrm{next}$ rather than $n+1$ because
the newly selected search need not supply the next observation.
To propose several locations, we
successively maximize the acquisition function (\cref{eq:nipv_acquisition})
over the remaining candidates, temporarily adding the selected location
to $\mathcal{P}$ before the next maximization.

\subsection{GP-informed initial brackets}
\label{subsec:surrogate_informed_bracketing}

A narrow initial bracket can reduce the number of bisection trials,
although verifying its endpoints can require additional simulations.
The worker checks the proposed endpoints with the numerical oracle. From
the posterior mean $\mu_n(\paramset)$ and latent posterior standard
deviation $\sigma_n(\paramset)$ of the log threshold, we form the
proposed endpoints
\begin{equation*}
 \begin{aligned}
 A_{v,\mathrm{GP}}^-
 &=
 \max\left\{
 A_v^{\min},
 \exp\bigl(\mu_n(\paramset)-\kappa\sigma_n(\paramset)\bigr)
 \right\},
 \\
 A_{v,\mathrm{GP}}^+
 &=
 \min\left\{
 A_v^{\max},
 \exp\bigl(\mu_n(\paramset)+\kappa\sigma_n(\paramset)\bigr)
 \right\}.
 \end{aligned}
\end{equation*}
Before clipping to the global amplitude interval
$[A_v^{\min},A_v^{\max}]$, the proposal extends three posterior
standard deviations ($\kappa=3$) on either side of the log-space mean.
If the prediction is unavailable or clipping yields an invalid proposal,
the search starts from the global bounds.

The worker verifies or adjusts the proposed bracket before bisection, using
the global bounds when needed. Endpoint checks add at most two simulations
relative to starting from a global bracket. Once verified, both brackets
use the same ignition criterion and bisection tolerance
(Supplementary Section~\ref{app:bracket_implementation}).

The runs described in~\cref{sec:results} with global brackets use the global bounds
throughout. Informed \Sync runs use global brackets for the initial design
and informed brackets for adaptive searches. Informed \Async runs can
use GP proposals before the initial design has finished
(\cref{subsec:scheduler_execution}).

Early GP fits can propose brackets wide enough that extra endpoint checks
outweigh the savings in bisection trials. For informed \Async{} runs, the
coordinator chooses between the GP proposal and the global bracket by
estimating the cost of endpoint checks and bisection trials
(Supplementary Section~\ref{app:bracket_implementation}).

\subsection{Actor-based execution and scheduling}
\label{subsec:scheduler_execution}

The coordinator \emph{admits} a search when it commits a parameter pair
for evaluation. It \emph{dispatches} the search when it assigns the
parameter pair and initial bracket to an available worker. A completed
search supplies an observation if it returns a valid threshold estimate.
The number of workers $W$ is fixed for a run and limits the number of
concurrent searches and the size of a \Sync batch. In either policy,
the coordinator queues searches for the same initial design
(\cref{subsec:threshold_surrogate}) in a fixed order and dispatches them
as workers become available.

Under \Sync{}, we fit the first GP only after all searches in the initial
design have finished. At each subsequent barrier, the advisor refits
the GP with the completed observations, and the coordinator checks
whether to stop, request probes, or admit new adaptive locations. For
ordinary adaptive sampling, the coordinator dispatches a batch of up to
$W$ searches at locations selected successively by the advisor using
\cref{eq:adaptive_selection}.
A probe-only batch
(\cref{subsec:stopping_criterion}) or the remaining search budget can
require a smaller batch. Every search in the batch finishes before the
GP is updated.

Under \Async{}, when a worker becomes available, the coordinator assigns
it the next search in the initial-design queue, if any. In runs with
informed brackets, the advisor can refit the GP as new valid thresholds
arrive once three are available, even while searches from the initial
design are still queued. These fits refresh the bracket proposals
before dispatch. The first adaptive decision requires an empty
initial-design queue, an idle worker, and at least three valid
thresholds. Other searches from the initial design can still be
running at that point. After the queue empties, new valid thresholds
trigger GP refits, and the coordinator decides which locations to
assign to idle workers, subject to the stopping checks in
\cref{subsec:stopping_criterion}. Because searches take different
amounts of time, most decisions follow a single completion, and the
coordinator assigns just one new search.

Subsequent fits can update the proposed endpoints of queued searches.
After dispatch, the worker verifies its bracket and refines it by
bisection. The acquisition accounts for queued and active locations
through $\mathcal{P}$, and their responses enter the training set after
completion. The coordinator can leave workers idle while it waits for
stopping probes (\cref{subsec:stopping_criterion}).

Under \Async{}, the advisor may shorten a proposal when additional locations
contribute little variance reduction or when fewer locations are forecast to
satisfy the posterior half-width bounds. The first adaptive decision fills
the available workers (Supplementary Section~\ref{app:scheduling_implementation}).

At each adaptive update, the advisor fits the GP and evaluates its
diagnostics before the coordinator checks the stopping conditions. If
the run needs more adaptive locations, the advisor computes acquisition
values from that same fit. The advisor refits the hyperparameters at
every update and reconsiders the input representation at every \Sync{} fit
and less frequently under \Async{} (Supplementary Section~\ref{app:scheduling_implementation}).

The experiments compare complete policies. They share the PDE solver,
bisection tolerance, acquisition criterion, and probe-error target.
Their initialization, bracket selection, representation-selection
frequency, and treatment of stopping probes differ as well as their
synchronization.

The actor implementation separates scheduling decisions from MPI execution
within each PDE simulation. An independent cancellation actor can interrupt
a running solver process (\cref{fig:actor_framework} and Supplementary
Section~\ref{app:scheduling_implementation}).

\subsection{Stopping diagnostics and termination}
\label{subsec:stopping_criterion}

We use prediction errors at additional parameter locations to decide
when to terminate the reconstruction. To contribute to the stopping
test, a prediction must be obtained from a GP fit satisfying the
conditions on posterior uncertainty and LOO residuals defined below,
before the corresponding threshold is known. We also impose limits on
the numbers of searches and GP updates (\cref{subsubsec:termination}).

\subsubsection{Assessing the GP approximation}
\label{subsubsec:readiness_diagnostics}

We assess the GP approximation using the relative half-width of the
posterior interval in amplitude units and the relative residuals
obtained by LOO prediction.

Dividing the half-width of the pointwise $95\%$ posterior interval by
the posterior median gives
\begin{equation}
 r_n(\boldsymbol{u}) = \sinh\bigl(1.96\sigma_n(\boldsymbol{u})\bigr).
 \label{eq:relative_posterior_width}
\end{equation}
We compute the maximum and root-mean-square (RMS) relative half-widths
\begin{equation*}
 U_{\max} = \max_{1\leq j\leq M}r_n(\boldsymbol{u}_j),
 \qquad
 U_{\mathrm{RMS}} =
 \left[\frac{1}{M}\sum_{j=1}^{M}r_n(\boldsymbol{u}_j)^2\right]^{1/2}
\end{equation*}
at $M=1024$ uniformly distributed scrambled Sobol points in
$\modeldomain$, drawn separately from those used for acquisition.
These quantities approximate the maximum and RMS relative half-widths
over $\modeldomain$, although $U_{\max}$ is not necessarily an upper
bound over the entire domain.

Using the notation of \cref{eq:loo_log_probability}, the LOO prediction
of the standardized observation is
\begin{equation*}
 \widehat{\bar z}_{-i} = \bar z_i-\frac{\alpha_i}{P_{ii}},
\end{equation*}
with the input representation (the selected coordinates and any
Kumaraswamy transformation), GP hyperparameters, and observation
standardization held fixed. The corresponding prediction in
log-threshold units is
\begin{equation*}
 \widehat z_{-i} = m_z+\sigma_z\widehat{\bar z}_{-i},
\end{equation*}
giving the absolute relative residual in amplitude units
\begin{equation*}
 e_i =
 \frac{\left|\exp(\widehat z_{-i})-\campest[i]\right|}
 {\campest[i]}.
\end{equation*}

To reduce the influence of boundary extrapolation, we compute the
maximum and RMS residuals, $L_{\max}$ and $L_{\mathrm{RMS}}$, over
observations at locations more than $0.05$ from the boundary of
$\modeldomain$. If fewer than four observations meet that condition,
we use all observations in the fit.

Using the bounds in Supplementary Table~\ref{tab:stopping_configuration}, we consider the GP fit
\emph{ready} to supply predictions for the stopping test when
\begin{equation*}
 \begin{aligned}
  U_{\max} &\leq 0.10, & U_{\mathrm{RMS}} &\leq 0.03,\\
  L_{\max} &\leq 0.12, & L_{\mathrm{RMS}} &\leq 0.035.
 \end{aligned}
\end{equation*}
Because the input representation and hyperparameters are determined
using the full dataset, the LOO residuals serve as internal diagnostics
rather than independent measures of prediction accuracy.

\subsubsection{Stopping from prospective prediction errors}
\label{subsubsec:probe_certified_stopping}

We test the GP at additional parameter locations, called \emph{probes}.
We take these locations in order from a two-dimensional Halton sequence
with bases 2 and 3 in the normalized domain $\modeldomain$ of the current
input representation. We exclude points closer than $0.01$ to any
attempted, pending, or earlier probe location. The sequence provides
space-filling locations independently of the posterior and acquisition
values.

To contribute to the stopping test, a probe must have a prediction from
a ready GP fit (\cref{subsubsec:readiness_diagnostics}) recorded before
its threshold is known. The coordinator admits probe searches
separately from ordinary adaptive searches. Ordinarily, it assigns a
probe to the current set on admission and records the advisor's
prediction before dispatch,
\begin{equation*}
\camppred[n_j](\paramset_j)
=
\exp\!\left(\mu_{n_j}(\paramset_j)\right),
\end{equation*}
where $n_j$ is the number of thresholds used in the fit. When the search
returns $\campest[j]$, we compare it with the recorded prediction before
using the new observation in a fit. This follows the prequential
principle~\cite{Dawid1984Prequential} and progressive
validation~\cite{BlumKalaiLangford1999}.

For the $q$ eligible probes in the current set that have returned valid
threshold estimates, the prospective relative RMS error is
\begin{equation*}
E_{\mathrm{probe}}
=
\left[
\frac{1}{q}
\sum_{j=1}^{q}
\left(
\frac{
\left|
\camppred[n_j](\paramset_j)
-
\campest[j]
\right|
}{
\campest[j]
}
\right)^2
\right]^{1/2}.
\end{equation*}
We stop admitting new searches when $q\geq6$ and
$E_{\mathrm{probe}}\leq0.01$ (Supplementary Table~\ref{tab:stopping_configuration}). If a complete set
misses the target, we may archive it and start a new set of six at the
next Halton locations. Each error belongs to the set in which its
prediction became eligible, even if the search finishes after that set
has been archived. We can archive at
most two sets. If the third complete set misses the target, ordinary
adaptive sampling continues until the search budget is exhausted. The
limits on searches and GP updates apply throughout
(\cref{subsubsec:termination}).

The prospective RMS error $E_{\mathrm{probe}}$ is computed from
predictions made using successive GP fits and therefore does not
measure the accuracy of the final GP approximation. We stop at the
first set that meets the criterion, without adjusting for repeated
testing. The criterion gives no formal error bound. We assess the final
surface independently at held-out locations in \cref{sec:results}.

Under \Sync{}, ready fits permit probe-only batches at barriers. If
the GP fit does not satisfy the readiness conditions, the coordinator
requests an ordinary adaptive batch. If an incomplete probe set already
exceeds the RMS target, we continue adaptive sampling until the search
budget is exhausted. This heuristic can forgo a successful test because
additional probes could lower the RMS error.

Under \Async{}, ready fits permit probe dispatch to available workers.
Dispatch pauses when six eligible probes are complete or running. The
coordinator can dispatch probes before readiness when the LOO bounds
hold and covariance conditioning on pending locations forecasts that the
half-width bounds will be met (\cref{eq:nipv_integrand,eq:relative_posterior_width}).

An early probe contributes to the stopping test only if a ready fit
replaces its prediction before it finishes. We call this \emph{promotion}.
Otherwise, a valid threshold contributes only to GP fitting. Supplementary
Section~\ref{app:probe_implementation} gives the dispatch, refit, and promotion rules.

\subsubsection{Termination and cancellation}
\label{subsubsec:termination}

We stop admitting new searches when the stopping criterion is satisfied
or a work limit is reached. In the reported settings, the search budget
is the operative limit and the GP-update cap is a safeguard. The reported
runs reached neither limit (Supplementary Table~\ref{tab:stopping_configuration} and Supplementary
Section~\ref{app:finalization}).

\Sync reaches the stopping decision at a barrier with no searches
active. Under \Async, the coordinator discards queued searches and
requests cancellation of unfinished searches through their cancellation
actors. Cancelling a threshold search precludes further trials at that parameter
pair, whereas early termination of a PDE simulation (\cref{subsec:early_out})
classifies the response at a single trial amplitude without necessarily
ending the search.

We retain a coarse estimate from a cancelled search only if PDE
simulations have classified both bracket endpoints, $A_v^->0$, and the
relative bracket half-width satisfies
\begin{equation*}
 \frac{h(\paramset)}
      {\campest(\paramset)}
 =
 \frac{A_v^+-A_v^-}
      {A_v^++A_v^-}
 \leq
 \varepsilon_{\mathrm{salv}}.
\end{equation*}
Here, $\varepsilon_{\mathrm{salv}}=0.25$. The condition $A_v^->0$
excludes brackets whose lower endpoint is still the global lower
bound. When a final refit uses a retained coarse estimate, its midpoint
and half-width enter the same observation model as for converged
searches (\cref{eq:gp_observation_noise}). Other cancelled searches
supply no threshold estimate for the GP.

The final \Sync{} fit includes all converged thresholds. Under \Async{},
the coordinator waits for unfinished searches to finish or acknowledge
cancellation. It requests a final refit if at least three valid converged
thresholds are available and their count differs from the count at the
last fit. Retaining only additional coarse estimates does not trigger
a refit. If the refit is triggered, it uses all valid converged thresholds,
including those received during cancellation, and any accepted coarse
estimates. The measured wall time includes any final refit.

\subsection{Code availability}

The framework implementation, together with instructions for building and
running it, is publicly available at \url{https://github.com/uofs-simlab/Actors-GP}.
The public release is version~1.0.0 (commit \texttt{9406bd4}).

\Needspace{7\baselineskip}
\subsection{Use of generative AI}

ChatGPT (OpenAI), including Codex, was used to assist with manuscript editing
and checks of mathematical statements and numerical consistency. The authors
reviewed the resulting suggestions and verification results and take full
responsibility for the accuracy and content of the manuscript.

\section{Results and discussion}
\label{sec:results}

We assess each surface at 24 fixed validation locations excluded from
training and stopping decisions. For the radial problem, we use 16 validation
locations distributed across the parameter domain and eight additional
locations at small stimulus radii. For the wave segment, the corresponding
numbers are 14 and 10. We compute the reference thresholds independently,
using the same bisection procedure and tolerances as in the adaptive searches.
We take the midpoint of each final bracket as the reference value $\campval$
at $\paramset_j$. The median relative bracket half-width
is $0.329\%$ for the radial problem and $0.314\%$ for the wave segment.
These widths measure bisection resolution and exclude PDE discretization
error. The pointwise relative error and relative RMS error are

\begin{equation*}
 \delta_j
 =
 \frac{
 \left|
 \camppred(\paramset_j)
 -
 \campval
 \right|
 }{
 \campval
 },
 \qquad
 \delta_{\mathrm{RMS}}
 =
 \left(
 \frac{1}{N_{\mathrm{val}}}
 \sum_{j=1}^{N_{\mathrm{val}}}
 \delta_j^2
 \right)^{1/2},
\end{equation*}
where $N_{\mathrm{val}}=24$. For completed adaptive runs, validation
predictions are obtained by bilinear interpolation of the archived
physical-amplitude prediction grid in logarithmic extent and linear
$\gamma$ coordinates. Where signed errors are reported, a positive value
indicates a prediction above the reference threshold.

All experiments ran on nodes of the Plato cluster at the University of
Saskatchewan. Each node has two 16-core Intel Xeon
Gold 6226R processors, 32 physical cores, and 192~GB of memory. Radial
runs used $W\in\{5,10,20\}$ workers on one node, with one core per search.
Wave-segment runs used two workers per node, with each PDE simulation occupying
16 ranks on a single processor socket, so $W=2N$ on $N=1$, 2, 4, and 8
nodes. At these worker counts, the 20 radial and 16 wave-segment searches
in the initial designs form full \Sync batches. Sequential baselines ($W=1$) used one core for the radial problem
and all 32 cores of one node for the wave segment. An additional eight-node
wave-segment comparison used one worker per node ($W=8$), with 32 ranks per
simulation. Early termination of individual PDE simulations is enabled
in all these runs.

We denote the scheduling policies with global initial brackets by \Sync-global and
\Async-global, and the GP-informed configurations by \Sync-informed and
\Async-informed (\cref{subsec:surrogate_informed_bracketing}). An informed
configuration can still use a global bracket at an individual location.
We ran each configuration three times, whereas each
sequential baseline and eight-node layout test was run once. \Sync repeats
produce identical samples, thresholds, and surfaces, so only their timings
vary. \Async decisions depend on completion order, which can change both
the timings and the sample locations. The repetitions assess timing and,
for \Async, sample-selection variability for a fixed initial design.

\subsection{Threshold surfaces and surrogate accuracy}
\label{subsec:surface_accuracy}

\begin{figure*}[!htbp]
\centering
\subfloat[Radial surface\label{fig:threshold_surfaces_a}]{\includegraphics[width=0.49\textwidth]{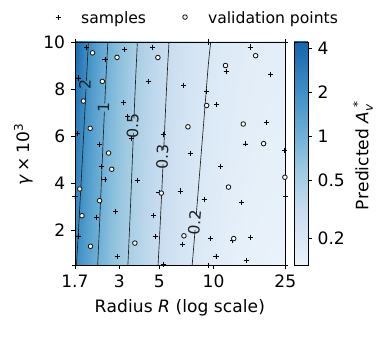}}\hfill
\subfloat[Radial validation errors\label{fig:threshold_surfaces_b}]{\includegraphics[width=0.49\textwidth]{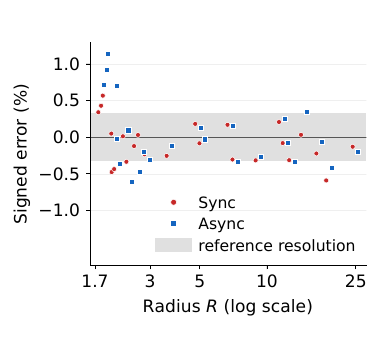}}\\
\subfloat[Wave-segment surface\label{fig:threshold_surfaces_c}]{\includegraphics[width=0.49\textwidth]{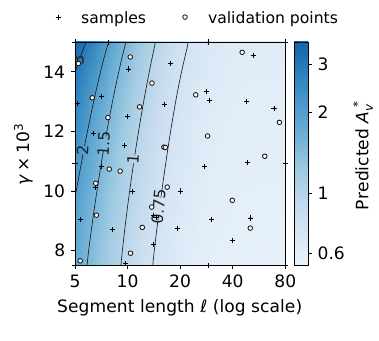}}\hfill
\subfloat[Wave-segment validation errors\label{fig:threshold_surfaces_d}]{\includegraphics[width=0.49\textwidth]{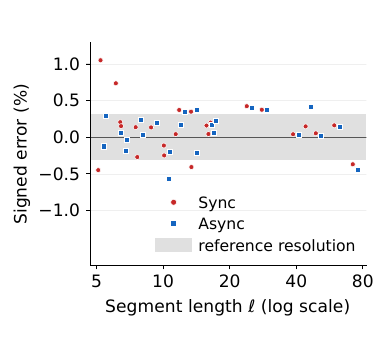}}
\caption{Reconstructed ignition-threshold surfaces and their validation errors.
(a)~and (c)~Final GP posterior median of $\camp$ for the first \Async run with global
brackets at the largest worker count ($W=20$ and 51~thresholds for the radial
problem, $W=16$ and 38~thresholds for the wave segment), on a logarithmic colour
scale with labelled contours, crosses marking the threshold samples, and
circles marking the validation points. (b)~and (d)~Signed relative errors
for the first \Sync and \Async runs with those worker counts and bracket
types, plotted against extent at the 24 validation points. Positive errors
indicate overestimation of the reference threshold. The shaded band spans
$\pm$ the median relative half-width of the reference brackets.}
\label{fig:threshold_surfaces}
\end{figure*}

For both geometries, the reconstructed \Async-global surfaces at the largest worker counts decrease with stimulus extent and generally increase with $\gamma$ (\cref{fig:threshold_surfaces_a,fig:threshold_surfaces_c}).
The latter trend is consistent with faster recovery opposing ignition. The
estimated threshold spans a much wider range for the radial problem
(0.136--4.32, a factor of about 32) than for the wave segment
(0.575--3.56, a factor of about 6.2). For both geometries, the largest
absolute relative validation error across the two illustrated runs occurs
at a small stimulus extent (\cref{fig:threshold_surfaces_b,fig:threshold_surfaces_d}).
The matched-count comparisons in \cref{subsec:sampling_efficiency} examine
whether adaptive sampling improves accuracy, particularly at small extents.

Across the 88 principal runs, including the four sequential baselines
and excluding the four additional eight-node layout experiments, the
relative RMS errors against independently computed numerical reference
thresholds range from
$0.27\%$ to $0.77\%$. The maximum absolute relative errors range from
$0.51\%$ to $2.17\%$ and exceed $1\%$ in 37 runs (Supplementary Fig.~\ref{fig:run_accuracy}).
The probe stopping target is an RMS criterion and supplies no pointwise
bound. The validation locations deliberately emphasize small stimulus
extents. The RMS errors weight these locations equally, so they do not
estimate uniformly weighted errors over the parameter domain.

The mean radial RMS error in \cref{tab:radial_results} is higher under
\Async in five of the six parallel configurations, with means of $0.44\%$
for \Async and $0.35\%$ for \Sync across the parallel runs. The wave-segment
means are both $0.35\%$ (\cref{tab:wave_results}). The relative half-widths of the reference brackets
span $0.25$--$0.49\%$,
which corresponds to an RMS reference uncertainty of about $0.2\%$
under a uniform model within each bracket. Differences of about a
tenth of a percentage point are small relative to that resolution.
The validation results support comparing reconstruction times at
similar observed accuracy (\cref{subsec:scheduling_results}).
Supplementary Section~\ref{app:additional_accuracy} provides the detailed validation and
surface comparisons.

\begin{table*}[!htbp]
  \caption{Radial results, reported as means over three runs with the
    standard deviation of the wall time. Sample counts include only
    converged searches.  The Trials column counts PDE simulations,
    including those from cancelled searches. The busy fraction is the
    accumulated completed-search time divided by the number of workers
    $W$ times the wall time.  Reduction denotes the percentage
    decrease in mean wall time from \Sync to \Async in the same
    configuration. RMS / max gives the relative RMS error and maximum
    absolute relative error at the validation locations.}
\label{tab:radial_results}
\centering
\small
\setlength{\tabcolsep}{2.5pt}
\begin{tabular}{@{}cllcccccc@{}}
\toprule
$W$ & Brackets & Policy & Samples & Trials & Wall time (min) & Busy & RMS / max (\%) & Reduction\\
\midrule
5 & global & \Sync & 31 & 361 & 8.69 $\pm$ 0.03 & 0.80 & 0.41 / 1.09 & \\
 &  & \Async & 32.3 & 380 & 7.83 $\pm$ 0.15 & 0.93 & 0.36 / 0.78 & 9.9\%\\
 & informed & \Sync & 31 & 299 & 6.87 $\pm$ 0.04 & 0.86 & 0.38 / 0.85 & \\
 &  & \Async & 38.0 & 315 & 6.50 $\pm$ 0.26 & 0.95 & 0.53 / 1.36 & 5.4\%\\
\midrule
10 & global & \Sync & 36 & 418 & 6.28 $\pm$ 0.29 & 0.70 & 0.35 / 1.07 & \\
 &  & \Async & 41.3 & 482 & 5.94 $\pm$ 0.04 & 0.88 & 0.35 / 0.72 & 5.5\%\\
 & informed & \Sync & 36 & 329 & 4.52 $\pm$ 0.02 & 0.77 & 0.31 / 0.79 & \\
 &  & \Async & 41 & 367 & 4.41 $\pm$ 0.14 & 0.93 & 0.43 / 0.99 & 2.4\%\\
\midrule
20 & global & \Sync & 46 & 543 & 5.23 $\pm$ 0.02 & 0.60 & 0.30 / 0.59 & \\
 &  & \Async & 52.0 & 612 & 4.47 $\pm$ 0.06 & 0.83 & 0.43 / 1.07 & 14.6\%\\
 & informed & \Sync & 46 & 382 & 3.49 $\pm$ 0.02 & 0.64 & 0.38 / 1.08 & \\
 &  & \Async & 50.7 & 477 & 3.21 $\pm$ 0.07 & 0.88 & 0.54 / 1.61 & 8.0\%\\
\bottomrule
\end{tabular}
\end{table*}

\begin{table*}[!htbp]
\caption{Wave-segment results with two 16-rank workers per node ($W=2N$
on $N$ nodes). Entries are means over three runs, with the standard
deviation of wall time. Samples count converged searches. Trials count
PDE simulations, including those from cancelled searches. The busy fraction
is the accumulated completed-search time divided by $W$ times the wall
time. RMS / max gives the relative RMS error and maximum absolute relative
error at the validation locations. Reduction is the percentage decrease in
mean wall time from \Sync to \Async at the same worker count and bracket type.}
\label{tab:wave_results}
\centering
\small
\setlength{\tabcolsep}{2.4pt}
\begin{tabular}{@{}cllcccccc@{}}
\toprule
$W$ & Brackets & Policy & Samples & Trials & Wall time (h) & Busy & RMS / max (\%) & Reduction\\
\midrule
2 & global & \Sync & 28 & 294 & 20.00 $\pm$ 0.14 & 0.94 & 0.38 / 0.86 & \\
 &  & \Async & 27 & 284 & 18.74 $\pm$ 0.12 & 0.98 & 0.37 / 0.86 & 6.3\%\\
 & informed & \Sync & 28 & 237 & 15.25 $\pm$ 0.19 & 0.95 & 0.36 / 0.99 & \\
 &  & \Async & 27 & 215 & 12.13 $\pm$ 0.17 & 1.00 & 0.40 / 0.94 & 20.5\%\\
\midrule
4 & global & \Sync & 30 & 315 & 12.13 $\pm$ 0.16 & 0.83 & 0.36 / 1.06 & \\
 &  & \Async & 27 & 282 & 9.58 $\pm$ 0.06 & 0.94 & 0.35 / 1.06 & 21.0\%\\
 & informed & \Sync & 30 & 252 & 9.05 $\pm$ 0.59 & 0.88 & 0.33 / 0.77 & \\
 &  & \Async & 27.7 & 232 & 6.79 $\pm$ 0.06 & 0.98 & 0.40 / 1.03 & 25.0\%\\
\midrule
8 & global & \Sync & 30 & 314 & 6.64 $\pm$ 0.47 & 0.76 & 0.38 / 1.10 & \\
 &  & \Async & 29.7 & 311 & 5.53 $\pm$ 0.14 & 0.88 & 0.32 / 0.78 & 16.7\%\\
 & informed & \Sync & 30 & 261 & 5.11 $\pm$ 0.02 & 0.78 & 0.33 / 0.78 & \\
 &  & \Async & 30.7 & 266 & 4.20 $\pm$ 0.07 & 0.94 & 0.39 / 1.20 & 17.8\%\\
\midrule
16 & global & \Sync & 38 & 400 & 6.50 $\pm$ 0.03 & 0.49 & 0.36 / 1.05 & \\
 &  & \Async & 37.0 & 398 & 3.67 $\pm$ 0.09 & 0.83 & 0.31 / 0.62 & 43.5\%\\
 & informed & \Sync & 38 & 311 & 4.48 $\pm$ 0.06 & 0.52 & 0.30 / 0.69 & \\
 &  & \Async & 42.3 & 362 & 2.91 $\pm$ 0.10 & 0.87 & 0.30 / 0.65 & 35.0\%\\
\bottomrule
\end{tabular}
\end{table*}

\subsection{Sampling: adaptive versus space-filling}
\label{subsec:sampling_efficiency}

\begin{figure*}[htbp]
\centering
\subfloat[Radial, $W=20$\label{fig:design_efficiency_a}]{\includegraphics[width=0.49\textwidth]{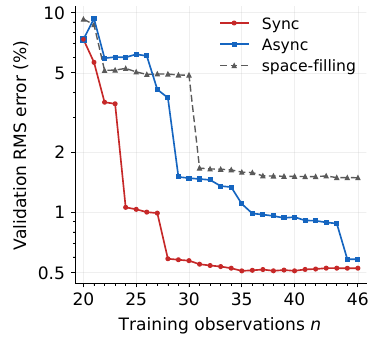}}\hfill
\subfloat[Wave segment, $W=16$\label{fig:design_efficiency_b}]{\includegraphics[width=0.49\textwidth]{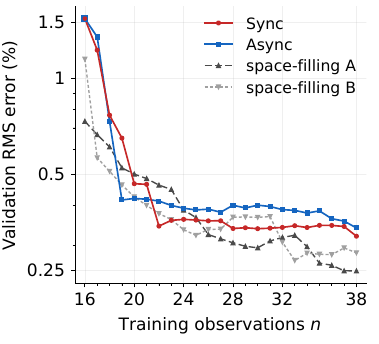}}
\caption{Validation RMS error at matched training-observation counts for the
adaptive and space-filling designs. At each $n$, we fit the same unwarped
GP specification to the first $n$ observations, using dispatch order for
adaptive runs and prescribed order for space-filling runs. Retained
coarse estimates from cancelled searches count as observations in the
wave-segment \Async prefixes. The curves extend from the initial design
to the largest count common to all designs.
The \Sync and \Async curves show means over the three global-bracket runs
per policy. The
coordinator dispatches the same sequence of locations in all three \Sync runs. The radial panel shows
one space-filling design and the wave-segment panel shows two (A and B).
Errors are relative to the computed reference thresholds.
\Cref{subsec:sampling_efficiency} examines how uncertainty in those
thresholds affects the comparison.}
\label{fig:design_efficiency}
\end{figure*}

At matched training-observation counts, adaptive sampling improves
radial validation accuracy over the tested space-filling design
(\cref{fig:design_efficiency_a}), mainly at small stimulus radii. For the
wave segment, the tested space-filling designs give comparable errors
(\cref{fig:design_efficiency_b}), and the small differences depend on the
choice of reference thresholds.

The adaptive designs come from global-bracket runs with $W=20$ for the
radial problem and $W=16$ for the wave segment. Both policies use the same
initial design within each geometry. We refit the same unwarped GP
specification to the first $n$ retained observations of each design,
using dispatch order for the adaptive runs and the prescribed order for
the space-filling runs. The adaptive observations include stopping probes
and any coarse estimates retained in the final fit. In wave-segment
\Async repeats 2 and 3, respectively, two and one retained coarse
estimates from cancelled searches bring the counts to 38 training
observations. We use their bracket midpoints and half-widths at their
original dispatch positions. These retrospective prefixes differ from the observation sets available
to the online GP after $n$ search completions. The hyperparameters are fitted separately for each refit. The
common GP specification and the construction of the one radial and two
wave-segment space-filling designs are given in Supplementary
Section~\ref{app:additional_sampling}. The initial designs differ between the adaptive and
space-filling runs, so an error difference at the initial count predates
adaptive acquisition.

For the radial problem, \Sync gives the lowest validation RMS error
at every common count beyond the initial design. At $n=46$, the
RMS errors at the eight additional small-radius locations are
$0.73\%$ for \Sync, $0.84\%$ on average for \Async, and $2.53\%$ for
space filling. At the other 16 locations, the corresponding values
are $0.38\%$, $0.39\%$, and $0.39\%$. For the wave segment, both
space-filling designs give lower errors than every adaptive run over
$n=32$--$38$ when the bracket midpoints serve as the references. The
acquisition gives greater weight to regions where the fitted log
threshold changes rapidly (\cref{eq:variation_density}). That emphasis
can help explain the radial improvement because the radial threshold
depends more strongly on stimulus extent. The validation sets emphasize
small extents and weight their 24 locations equally. These results
describe those sets and the tested designs, including only one radial
space-filling design.

To assess sensitivity to reference uncertainty, we vary each validation
threshold within its final bisection bracket while holding the fitted
predictions fixed. At $n=46$, every radial adaptive fit has an RMS
error of at most $0.88\%$, whereas the space-filling error is at least
$1.28\%$. The wave-segment bounds overlap at every common count
$n\geq24$. We also draw $10^5$ sets of reference thresholds uniformly
within their brackets, using the same references for every design in
each draw. Every radial adaptive fit has lower error than space filling
in every draw over $n=30$--$46$. Both wave-segment space-filling designs
outperform every adaptive fit in $95\%$ of draws at $n=36$ and $84\%$ at
$n=38$. The radial ordering persists under the tested reference
uncertainty, whereas the wave-segment ordering is less robust. These checks vary the validation references while keeping the training data fixed.

The final fits use selected input warps and are compared at their
respective endpoints, with probe-based stopping for the adaptive runs
and prescribed counts for the space-filling runs. In the radial
comparison, the final adaptive fits at $W=20$ have errors of
$0.30$--$0.45\%$, compared with $0.77\%$ for the 48-location
space-filling design. For the wave segment, the final errors across
the designs lie within $0.27$--$0.37\%$. These comparisons combine
differences in placement, sample count, and the fitted GP. Supplementary
Section~\ref{app:additional_sampling} gives the individual results.

\subsection{Cost of a threshold search}
\label{subsec:search_cost}

Early termination reduces the time per PDE simulation, and GP-informed
initial brackets reduce the number of simulations per threshold search.
Wave-segment searches still have a wider range of durations than radial
searches, with consequences for synchronous batches.

In paired tests with identical inputs and core sets, all 560 radial
classifications agree without early-out and with only the non-ignition
criterion enabled. The radial propagation test keeps the non-ignition
criterion enabled. All 2{,}727 classifications agree when the detector
stops integration on propagation or only records diagnostics. All 314
wave-segment classifications agree without early-out and with both early-out
criteria enabled. Mean simulation wall times fall by factors of 31 and 22 for non-igniting and
igniting radial trials, respectively, and by 2.5 and 2.2 for the
corresponding wave-segment trials (Supplementary Table~\ref{tab:early_out}). The radial
reductions are larger because the reference observation times far exceed
the times at early termination. In a paired wave-segment \Sync comparison
with eight workers and informed brackets, enabling both early-out criteria
reduces reconstruction wall time from 12.2 to 5.1~h with the same sample
locations and thresholds.
Supplementary Section~\ref{app:additional_cost} gives the other paired timing results.

Informed brackets lower the total number of PDE trials in every matched
production configuration (\cref{tab:radial_results,tab:wave_results}). With
global brackets, adaptive searches average 11.6 PDE simulations
for the radial problem and 10.4 for the wave segment. In informed-bracket
configurations, the averages fall to 5.8 under \Sync and 6.8 under
\Async for the radial problem, and to 6.2 and 6.5 for the wave segment.
Early \Async fits use fewer thresholds and can propose wider brackets,
which may contribute to the differences between the policies. The
median adaptive-search times with global brackets are 1.2--1.3~min for
the radial problem and 73~min for the wave segment. For informed-bracket configurations, the corresponding medians are
0.7~min and 32--33~min.

Trial cost can depend strongly on whether the response ignites or
decays. In the radial timing tests, the ratio of the two outcome-specific
mean simulation times falls from 54 with only the non-ignition criterion
enabled to 2.5 with both early-out criteria enabled. This reduces
the cost imbalance between outcomes. Near the threshold, excitation
can persist for a long time, consistent with trajectories passing
close to an unstable critical solution~\cite{IdrisBiktashev2008,Marcotte2020}.
When we compare relative distances to the threshold of $0.1$--$1$
with those below $0.003$, median detector-crossing times for
igniting simulations rise from 104 to 133 for the radial problem
and from 119 to 144 for the wave segment. The latest wave-segment crossing occurs
at $t=162$ with $T=180$. Tighter bisection tolerances may require
reassessing the observation window (Supplementary Section~\ref{app:additional_cost}).

With global brackets, the 10th--90th percentile ranges of complete
search times are 0.9--1.7~min for radial searches and 49--119~min for
wave-segment searches. The larger wave segments increase the cost per
trial, and the slowest initial-design searches take 162--173~min on
16 ranks. Because an entire \Sync batch waits for its slowest search,
these long durations can leave most workers idle at a barrier.

\subsection{Parallel execution: time to the stopping criterion}
\label{subsec:scheduling_results}

\begin{figure*}[!htbp]
\centering
\subfloat[Radial\label{fig:scaling_a}]{\includegraphics[width=0.49\textwidth]{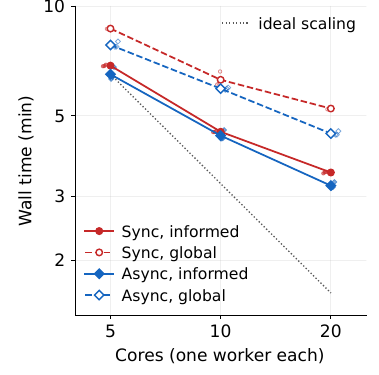}}\hfill
\subfloat[Wave segment\label{fig:scaling_b}]{\includegraphics[width=0.49\textwidth]{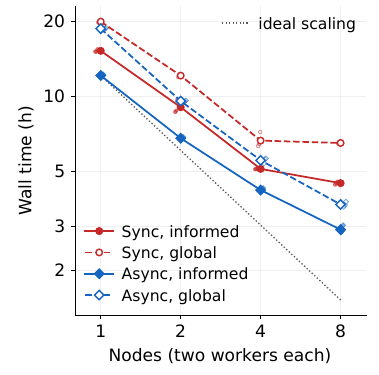}}
\caption{Parallel wall time to the stopping criterion. The radial panel shows
time in minutes by number of worker cores, with one worker per core. The wave-segment
panel shows time in hours by number of nodes, with two 16-rank workers per
node ($W=2N$). Small markers show individual runs, and lines connect the mean
times for each policy and bracket type. In each panel, the dotted line
represents ideal scaling for a fixed workload, using the \Async-informed mean
wall time at the smallest plotted worker count as the reference.}
\label{fig:scaling}
\end{figure*}

At matched worker counts and resources per threshold search, mean time
to the stopping criterion is 2.4--14.6\% shorter under \Async for the
radial problem and 6.3--43.5\% shorter for the wave segment
(\cref{fig:scaling_a,fig:scaling_b}). The means in
\cref{tab:radial_results,tab:wave_results} compare complete policies, including
differences in
initialization, bracket selection, GP updates and representation
selection, and the treatment of probes
(\cref{subsec:scheduler_execution}). Increasing the worker count reduces
mean wall time in these tests, though it can change the number of samples
and simulations required to reach the stopping criterion. Synchronous
wave-segment wall times change little between four and eight nodes
(\cref{fig:scaling_b}).
Supplementary Section~\ref{app:additional_parallel} gives the speedups relative to the sequential
baselines.

\Async uses 5--25\% more PDE simulations than \Sync in the radial
configurations (\cref{tab:radial_results}). Wave-segment counts range from
10.5\% fewer to 16.5\% more (\cref{tab:wave_results}). These counts include
trials from cancelled searches. To measure
worker use in one run, let $B$ be the accumulated elapsed time of
completed searches, $W$ the number of workers, and $t_{\mathrm{wall}}$
the reconstruction wall time. The busy fraction is
$b=B/(W t_{\mathrm{wall}})$.
The numerator excludes time spent on cancelled searches.

\begin{figure*}[htbp]
\centering
\subfloat[Radial, $W=20$\label{fig:occupancy_a}]{\includegraphics[width=0.49\textwidth]{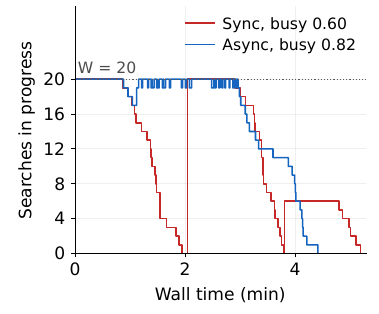}}\hfill
\subfloat[Wave segment, $W=16$\label{fig:occupancy_b}]{\includegraphics[width=0.49\textwidth]{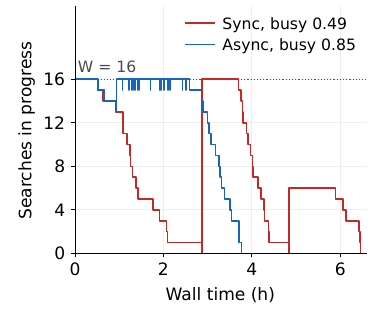}}
\caption{Threshold searches in progress during the first run of the
global-bracket configurations with the most workers. The dotted line marks
the number of workers $W$. The busy fraction in each legend is the
accumulated time of completed searches divided by $W$ times the wall time.}
\label{fig:occupancy}
\end{figure*}

Under \Sync, workers that finish early wait for the other searches
in their batch, as the decrease in active radial searches before each
barrier illustrates (\cref{fig:occupancy_a}). In the illustrated 16-worker
wave-segment run with global brackets, one large-$\len$ initial-design
search keeps a single worker busy for about 47~min while 15 workers wait
(\cref{fig:occupancy_b}). At $W=16$, the wave-segment busy fractions are
0.49--0.52 under \Sync and 0.83--0.87 under \Async (\cref{tab:wave_results}). The short and
relatively uniform radial searches leave less waiting time to recover.
At $W=20$, the advisor spends 19--26\% of radial \Async wall time on GP
fitting, diagnostics, and acquisition, compared with 3--4\% under
\Sync. These operations account for at most $0.7\%$ of wave-segment
wall time. Advisor work can overlap active searches, although a worker
that finishes while the advisor is busy may have to wait for its next
threshold search.

\begin{figure*}[!htbp]
\centering
\subfloat[Radial, $W=20$\label{fig:time_to_accuracy_a}]{\includegraphics[width=0.49\textwidth]{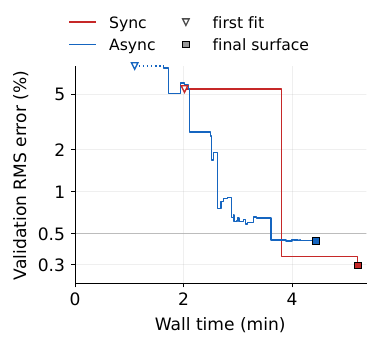}}\hfill
\subfloat[Wave segment, $W=16$\label{fig:time_to_accuracy_b}]{\includegraphics[width=0.49\textwidth]{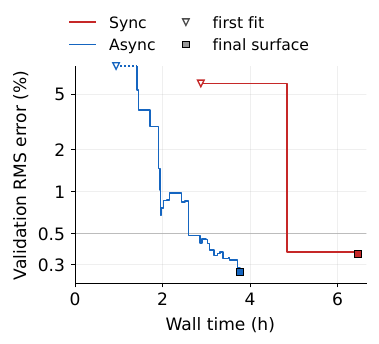}}
\caption{Validation RMS error during the first global-bracket runs at the
largest worker counts, also shown in \cref{fig:occupancy}. Each curve gives
the relative RMS error of the latest GP fit against the 24 reference
thresholds and changes only when a new fit becomes available. Triangles mark
the first fit of each run, squares mark the final surfaces, and the grey line
marks $0.5\%$ RMS error as a reference level. Triangles and dotted segments
drawn along the top edge mark fits whose error lies above the plotted range,
including the first \Async fits.}
\label{fig:time_to_accuracy}
\end{figure*}

At the largest worker counts with global brackets, the first runs show
earlier attainment of $0.5\%$ held-out RMS error under \Async
(\cref{fig:time_to_accuracy_a,fig:time_to_accuracy_b}). Across the repeats,
\Async first reaches that level 5--24\% sooner for the radial problem and
40--47\% sooner for the wave segment. Under \Async, the advisor begins
fitting before the initial design
has finished. The first fits use only three thresholds. One wave-segment
repeat briefly rises above $0.5\%$ again, so first attainment can
precede sustained accuracy. Supplementary Section~\ref{app:additional_parallel} gives the fit
and error-crossing times.

Informed brackets also shorten reconstruction in both policies. Relative
to global brackets, mean wall times decrease by 21--33\% under \Sync
and 17--28\% under \Async for the radial problem, and by 23--31\% and
21--35\%, respectively, for the wave segment
(\cref{tab:radial_results,tab:wave_results}). In the informed-bracket
configurations, \Async can use GP proposals from the first fit, whereas
\Sync waits until the initial design is complete.

With $N$ nodes and $M$ MPI ranks per simulation, $W=32N/M$ workers are
available in the tested layouts. Fewer ranks per simulation allow more
concurrent searches, whereas more ranks shorten individual simulations.
In the solver measurements, doubling $M$ from 4 to 8, 8 to 16, or 16 to
32 reduces total wall time by a factor of 1.7--1.8
(Supplementary Fig.~\ref{fig:layout_choice_a}). The saved-fit acquisition test returns 25--37
eligible locations after 16 observations and 6--8 near the end of a run
when asked for 64 locations (Supplementary Fig.~\ref{fig:layout_choice_b}). Those counts
describe the tested requests. They do not set a general limit on
concurrency. The production layout of two 16-rank workers per node
balances the two considerations.

Rescaling the measured times predicts a benefit from one 32-rank
worker per node on eight nodes (Supplementary Section~\ref{app:additional_parallel}). The
single-run checks at this alternative layout are compared with the
means of the replicated production configurations with two 16-rank
workers per node.
The measured wall times decrease by 41\% and 31\% for \Sync with
global and informed brackets, respectively, and by 3\% and 15\% for
\Async, with RMS errors of 0.33--0.41\% in the alternative layout.
With both policies using one 32-rank worker per node, \Async wall
time is 7\% lower with global brackets and 20\% lower with informed
brackets. With two 16-rank workers per node, the corresponding reductions
are about 44\% and 35\%. This comparison shows how the rank allocation
can narrow the wall-time gap between policies.

\Needspace{10\baselineskip}
\section{Conclusions}
\label{sec:conclusion}

We have developed an actor-based adaptive method for reconstructing
ignition-threshold surfaces that addresses three sources of computational cost:
the number of threshold searches, the cost of each search, and the time workers
spend idle during parallel execution. We fit a Gaussian process (GP) to the log
of the ignition threshold and select additional parameter pairs to reduce the
integrated posterior variance, giving greater weight to regions where the
fitted log threshold varies rapidly and accounting for pending searches. The
GP also supplies informed brackets based on the predicted threshold and its
uncertainty. Workers verify or adjust these brackets before bisection, using
the global amplitude bounds when necessary. Early termination (early-out)
further reduces search costs by stopping individual PDE simulations when
numerical criteria for propagation or decay are met.

Posterior uncertainty and leave-one-out residuals determine when a GP fit is
ready to supply predictions for the stopping test. We stop admitting new
searches when the relative RMS prediction error for at least six eligible probes
is at most 1\%, using predictions recorded before the corresponding threshold
estimates are known. Under asynchronous scheduling, the coordinator then
cancels unfinished searches. Although the stopping criterion provides no
formal accuracy bound for the final surface, the results of all 88 principal
runs for circular and finite wave-segment stimuli in the FitzHugh--Nagumo
system give relative RMS errors of 0.27--0.77\% on separate 24-point validation
sets with independently computed numerical reference thresholds.

At matched training-observation counts, adaptive sampling improves radial
validation accuracy relative to the one tested space-filling design, primarily
at small stimulus radii. For the wave segment, where the threshold depends less
strongly on stimulus extent, the two tested space-filling designs are
competitive, and the small differences in accuracy are sensitive to
reference-bracket uncertainty. Early-out reduces mean PDE simulation times by
factors of 22--31 for the radial problem and 2.2--2.5 for the wave segment,
without changing the ignition classifications in the paired tests. Informed
brackets reduce the mean number of simulations per adaptive threshold search
from 11.6 to 5.8--6.8 for the radial problem and from 10.4 to 6.2--6.5 for the
wave segment.

The Actor Model separates the coordination of threshold searches from
parallel execution within individual PDE simulations. Asynchronous scheduling
allows the advisor to update the GP and the coordinator to assign new searches
without waiting for an entire batch to finish. At matched worker counts and
resources per search, the tested asynchronous policy reduces mean
reconstruction wall time by 2.4--14.6\% for radial stimuli and 6.3--43.5\% for
wave-segment stimuli relative to the synchronous policy. Asynchronous
scheduling also provides accurate intermediate approximations earlier. Shorter
wall times can accompany more PDE trials because less time is spent waiting
at batch barriers. The benefit is greatest when search durations vary widely
and GP calculations are inexpensive relative to threshold searches. The gains
also depend on the allocation of resources between concurrent searches and MPI
ranks per simulation. In the single-run comparisons with one 32-rank worker per
node on eight nodes, asynchronous wall times are 7\% and 20\% lower than
synchronous times with global and informed brackets, respectively.

As the reconstructed surface becomes better resolved, fewer concurrent searches
may be useful, suggesting that the balance between the number of workers and
the number of MPI ranks per simulation could be adjusted during reconstruction.
The separation between actor scheduling and solver execution would facilitate
this extension without modifying the solver. More generally, the approach can
be extended to other problems in which a binary simulation outcome depends
monotonically on a scalar control parameter over the search interval, provided
that reliable numerical outcome criteria are available and GP calculations
remain inexpensive relative to threshold searches.

\section*{Data availability}

The supporting numerical data, analysis scripts, configurations, and
verification records are publicly available on Zenodo at
\url{https://doi.org/10.5281/zenodo.24517396}.

\bibliography{sn-bibliography}

\begin{samepage}
\section*{Acknowledgements and funding}

The computations used the Plato cluster at the University of Saskatchewan.

\nopagebreak
R.J.S. acknowledges support from the Natural Sciences and Engineering
Research Council of Canada (NSERC) through Discovery Grants RGPIN-2020-04467
and RGPIN-2026-07171. This research was also supported by the Cooperative
Institute for Research to Operations in Hydrology (CIROH) with funding under
award NA22NWS4320003 from the NOAA Cooperative Institute Program. The
statements, findings, conclusions, and recommendations are those of the
author(s) and do not necessarily reflect the opinions of NOAA.
\end{samepage}

\section*{Author contributions}

Mohammad Mahdi Moayeri developed and implemented the computational framework,
conducted the simulations and analyses, and drafted the manuscript.
Christopher D. Marcotte contributed to the excitable-media formulation,
methodological development, and interpretation of the results. Raymond J.
Spiteri contributed to study design and methodological development, supervised
the project, and obtained funding. All authors reviewed and edited the
manuscript.

\section*{Additional information}

\subsection*{Competing interests}
The authors declare no competing interests.

\clearpage

\clearpage
\pdfbookmark[0]{Supplementary Information}{supplementary-information}
\setcounter{section}{0}
\setcounter{equation}{0}
\setcounter{figure}{0}
\setcounter{table}{0}
\renewcommand{\thesection}{S\arabic{section}}
\renewcommand{\theequation}{S\arabic{equation}}
\renewcommand{\thefigure}{S\arabic{figure}}
\renewcommand{\thetable}{S\arabic{table}}
\crefname{section}{Supplementary Section}{Supplementary Sections}
\Crefname{section}{Supplementary Section}{Supplementary Sections}
\crefname{subsection}{Supplementary Section}{Supplementary Sections}
\Crefname{subsection}{Supplementary Section}{Supplementary Sections}
\crefname{subsubsection}{Supplementary Section}{Supplementary Sections}
\Crefname{subsubsection}{Supplementary Section}{Supplementary Sections}
\crefname{figure}{Supplementary Fig.}{Supplementary Figs.}
\Crefname{figure}{Supplementary Figure}{Supplementary Figures}
\crefname{subfigure}{Supplementary Fig.}{Supplementary Figs.}
\Crefname{subfigure}{Supplementary Figure}{Supplementary Figures}
\crefname{table}{Supplementary Table}{Supplementary Tables}
\Crefname{table}{Supplementary Table}{Supplementary Tables}

\begin{center}
{\Large\textbf{Supplementary Information}}\\[6pt]
{\large Actor-Based Adaptive Reconstruction of Ignition-Threshold Surfaces in
Excitable Media using Gaussian Processes}
\end{center}

\bigskip
\noindent References explicitly identified as belonging to the main manuscript
refer to the main text. All other section, figure, and table references are
local to this Supplementary Information; citations refer to the reference list
of the main manuscript.

\section{Checks of the ignition criteria}
\label{app:ignition_checks}

The numerical checks below support the monotonicity assumption, the
choice of radial observation time, and the propagation and non-ignition
criteria over the sampled parameter and amplitude ranges.

\subsection{Monotonicity and bracket checks}
\label{app:monotonicity_checks}

We checked the monotonicity assumption against the amplitude traces from all
92 final runs in Section~\ref{sec:results} of the main manuscript, including the four additional eight-node
layout experiments. These runs comprise 31{,}463 completed PDE simulations in
3{,}203 searches at 325 parameter locations. For the 20 searches cancelled
at termination, we include only the completed trials.
Most of these trials cannot test monotonicity. Within a single search,
bisection places each trial inside the bracket set by earlier trials, so
either outcome preserves their ordering. Searches at the same location that
start from the global amplitude interval
(Section~\ref{subsec:direct_threshold} of the main manuscript) also repeat the same sequence of amplitudes,
as occurs for the shared initial design across runs. In total, 26{,}153
trials repeated an amplitude at the same location. All outcomes at repeated
amplitudes agreed.

To test monotonicity at a trial amplitude, we use a different search at the
same parameter location that did not evaluate that amplitude. The other
search must contain an igniting trial at a smaller amplitude or a
non-igniting trial at a larger amplitude. Counting each amplitude once at
each location gives 3{,}453 such trials at 155 locations. Each comparison
involved a GP-informed search
(Section~\ref{subsec:surrogate_informed_bracketing} of the main manuscript), and none violated the expected
ordering. For these comparisons, we estimate the threshold at each
location by the midpoint between the largest non-igniting and the
smallest igniting amplitudes across searches. Most tested amplitudes
lie near the estimate, with 1{,}903 within $5\%$ and only 21 below half
its value. The separate amplitude scan described below also tested
amplitudes well below and above the thresholds and found no violation.

In the final runs, 863 of the 869 GP-proposed intervals were verified
as proposed. In the remaining six cases, all in the radial problem, the
proposed lower endpoint ignited and the search resumed from the global
lower bound. The brackets from global-bracket and GP-informed
searches overlapped at all 143 parameter locations searched by both
methods. Across parameter locations, the median ratio of the lowest tested
amplitude to this threshold estimate was 0.72 for the radial problem and
0.78 for the wave segment.
A search cannot rule out ignition below the lowest amplitude it tests.
We therefore used the solvers, settings, and oracle of the final runs for a
separate amplitude scan. At 170 radial locations and nine wave-segment
locations, we tested amplitudes below and above the narrowest bracket
observed at that location. None of the 3{,}401
amplitudes below the brackets ignited, and all 1{,}611 above them ignited.

\subsection{Radial observation time and boundary clearance}
\label{app:radial_boundary_checks}

The observation time $T_R$ in~equation~(\ref{eq:radial_observation_time}) of the main manuscript uses the
stable pulse speed $c_{\mathrm{fast}}(\gamma)$. Over the radial parameter
domain, the speed rises from $0.5154$ at $\gamma=5\times10^{-4}$ to
$0.5185$ near $\gamma=6.6\times10^{-4}$, then decreases to $0.4825$ at
$\gamma=10^{-2}$. The boundary check below compares $T_R$ with the estimated
arrival time of a scalar bistable front at $H=1500$.

The leading edge of a ring invades the
resting state, where $w=0$. Because $D_w=0$, the recovery variable satisfies
$w(r,t)=\gamma\alpha\int_0^t e^{-\gamma(t-s)}v(r,s)\,\mathrm{d}s$.
The recovery variable remains nonnegative wherever $v$ has remained
nonnegative. In the wake of the pulse, a negative $w(r,t)$ requires negative
$v(r,s)$ at some earlier time $s<t$, irrespective of the current sign of $v$.

If $w\geq-\epsilon$ throughout the domain up to $T_R$, then $v$ is a
subsolution of the scalar bistable equation obtained from~equation~(\ref{eq:fhn_v}) of the main manuscript
with $w=-\epsilon$. Let $a_\epsilon<b_\epsilon<d_\epsilon$ be the three
real roots of $f_\epsilon(v)=v(1-v)(v-\beta)+\epsilon$. A decreasing
travelling front $U(x-ct)$ from $d_\epsilon$ to $a_\epsilon$ satisfies
$U'=-(U-a_\epsilon)(d_\epsilon-U)/\sqrt{2}$. Substitution into
$U''+cU'+f_\epsilon(U)=0$ gives
$c_N(\epsilon)=(a_\epsilon+d_\epsilon-2b_\epsilon)/\sqrt{2}$.
At $\epsilon=0$, this reduces to
\mbox{$c_N=c_N(0)=(1-2\beta)/\sqrt{2}\approx0.521$}~\cite{Keener2009}.
Because the roots sum to $1+\beta$ and $b_\epsilon$ decreases with $\epsilon$
($f_\epsilon'(b_\epsilon)>0$), the speed increases on the interval considered.

Curvature further slows the expansion of a ring. The observation at $T_R$
precedes the estimated boundary arrival of an established front travelling at
$c_N(\epsilon)$ if $\eta\,c_N(\epsilon)<c_{\mathrm{fast}}(\gamma)$.
At $\epsilon=7.8\times10^{-4}$ the exact formula gives
$\eta\,c_N(\epsilon)\approx0.482488855<0.4825$, the minimum of
$c_{\mathrm{fast}}$ over the radial domain. The speed condition thus holds
for $0\leq\epsilon\leq7.8\times10^{-4}$. The radial PDE tests in
\cref{app:non_ignition_checks} recorded undershoots of $w$ within this
bound. The smallest margin between $c_{\mathrm{fast}}/\eta$ and
$c_N(\epsilon)$ occurs at $\gamma=10^{-2}$, where
$c_{\mathrm{fast}}/\eta\approx0.536$.

At $T_R$, a front starting from $r=R$ at $t=0$ and travelling at speed $c_N$
would remain approximately $42$--$144$ length units from the boundary, or
$2.8$--$9.6\%$ of $H-R$. The asymptotic speed does not bound the initial
transient, so we also checked the extent of excitation ahead of $R+c_Nt$. For $\amp\leq5$,
the initial stimulus exceeds $v_e$ at most $0.28$ beyond $R$. In every radial
simulation of the final runs and the amplitude scan
(\cref{app:monotonicity_checks}), the excited region extended no more than
$1.3$ length units beyond $R+c_Nt$ at any recorded time. Thus, the recorded
excursions were smaller than the estimated boundary clearance.

With the propagation detector recording diagnostics only, the rings in the 1{,}689 igniting
radial trials in Section~\ref{subsec:search_cost} of the main manuscript expanded at
$0.995$--$1.004$ times $c_{\mathrm{fast}}(\gamma)$. At $T_R$, they had
travelled $86$--$90\%$ of $H-R$, with peak $v$ above $0.93$ and excited-area
fraction above $0.029$.

\subsection{Recovery-variable undershoot and the non-ignition criterion}
\label{app:non_ignition_checks}

The reaction-term argument for the non-ignition criterion
(Section~\ref{subsec:early_out} of the main manuscript) can be weakened by negative values of $w$.
We checked the undershoot in the space-clamped system and in full-length
PDE simulations.

In the space-clamped system $v'=v(1-v)(v-\beta)-w$,
$w'=\gamma(\alpha v-w)$, the linearized discriminant is
$(\beta-\gamma)^2-4\alpha\gamma$. In the range studied, the resting state
is a node below $\gamma_*=0.009999965$ (rounded), has a repeated eigenvalue
at $\gamma_*$, and is a focus above it. For the tested stimulus amplitudes
from $0.05$ to $5$ and the tested refractory-band initial conditions,
$w$ did not undershoot zero at the sampled values of $\gamma$ up to $0.010$.
The undershoot reaches $1.3\times10^{-6}$ at $\gamma=0.0125$ and $1.4\times10^{-5}$ at
$\gamma=0.015$.

The PDE solutions show larger undershoots in $w$. A collapsing stimulus
leaves regions of negative $v$ where $w$ is still decaying. We therefore recorded
the extrema of $w$ with the production solver in full-length simulations
without early-out at corner and edge locations of both domains, at amplitudes from half
the threshold to $5$ in the radial problem and at the bracket endpoints in
the wave segment.

In the radial tests, $w$ reached $-4.5\times10^{-4}$ overall. After the
non-ignition window closed, $w$ stayed above $-2.2\times10^{-4}$ at the maximizer
of $v$. Under this bound on $w$, a maximum of $v$ below $v_n$ could
increase only while below $0.002$. The maximum stayed below $0.018$
over the remaining $2{,}500$ time units. In 222 archived radial simulations
run to $T_R$ without early-out, the maximum of $v$ also remained below
$0.018$ after the non-ignition window closed.

In the wave-segment tests, the prescribed refractory band drove $w$ down to
$-0.014$ near the band edges. In one of the four non-igniting simulations, $w$ at
the maximizer of $v$ reached $-0.0042$ after the non-ignition window. The
reaction-term argument therefore does not exclude an upward crossing of
$v_n$ in that simulation. In all four non-igniting simulations, the maximum of $v$
nevertheless remained below $0.007$ from the end of that window to
$t=180$. Ignition classifications also agreed in the paired tests of the
non-ignition criterion (Section~\ref{subsec:search_cost} of the main manuscript).

\subsection{Wave-segment detector and observation time}
\label{app:wave_segment_checks}

We compared detector positions and observation times in calibration runs,
with the stimulus, domain, and mesh parameters fixed within each comparison.
In the calibration runs, the solver recorded diagnostics at initialization
and every 10 accepted steps, with an additional record at the final step
if needed. The detector used records at or after $t=6$ and a peak
threshold of $0.3$. In production, the solver used the same recording
scheme with a stride of 20 accepted steps, and the detector used records
at or after $t=0.5$ and a peak threshold of $0.5$
(Sections~\ref{subsec:wave_segment_stimulus} and~\ref{subsec:numerical_discretization} of the main manuscript).
Detectors at $x_D=30$, $50$, and $70$ gave identical bisection brackets and
midpoint estimates at $\len=20$ for $\gamma\in\{0.01,0.0125,0.015\}$.
Final times of $T=160$ and $T=200$ also gave identical threshold estimates
at $\gamma=0.015$ for $\len\in\{5,10,50,80\}$ and at $\gamma=0.01$ for
$\len\in\{5,10\}$. We re-evaluated the archived diagnostics of all 155
calibration simulations using the production recording stride, detector start
time, and peak threshold, retaining each simulation's detector position and
final time. No classification changed, so the reconstructed brackets were
identical.

We limited each calibration search to six bisection steps, leaving a wider
bracket than required by~equation~(\ref{eq:bisection_stopping}) of the main manuscript. The relative bracket
width $(A_v^+-A_v^-)/\campest$ was $2.0$--$2.5\%$ at $\len\geq20$
and $4.4$--$15\%$ at $\len\leq10$. The detector and observation-time
comparisons therefore show agreement only at this coarser resolution.
At $x_D=50$, detector crossings in the calibration searches occurred before
$t=150$. The production runs used narrower brackets and recorded crossings
up to $t=162$ (Section~\ref{subsec:search_cost} of the main manuscript), still within the final time
$T=180$.

\clearpage
\section{Implementation details}
\label{app:implementation_details}

These settings specify how we implement the threshold searches, GP fits, and
scheduling policies in Section~\ref{sec:method} of the main manuscript.
\Cref{tab:stopping_configuration} gives the initial design sizes,
readiness bounds, and work limits.

\subsection{GP fitting and initialization}
\label{app:gp_fitting}

The GP fits in Section~\ref{subsubsec:gp_fitting} of the main manuscript use
BoTorch~0.11.1~\cite{botorch} and GPyTorch~1.11~\cite{gpytorch}.
BoTorch provides the transformations of the input coordinates and
observations. The covariance hyperparameters use the default
BoTorch/GPyTorch priors.
Independent standard normal priors on $\log a_j$ and $\log b_j$ centre
the warp on the identity $a_j=b_j=1$ while allowing the data to support
departures. We use BoTorch's default fitting routine, L-BFGS-B with up
to five attempts. The coordinator supplies an explicit seed for each
fit.

For warped models, we also try the preceding fit's hyperparameters if the
input representation is unchanged and the preceding observations are a
subset of the current data. We rescale the reused hyperparameters to the
current output standardization and retain the fit with the larger
penalized marginal likelihood.

For input-representation selection with fewer than eight observations,
we use a logarithmic coordinate when its upper bound is at least four
times its lower bound. From eight observations onward, we fit an unwarped GP for
each of the four linear and logarithmic coordinate pairs.

\subsection{Acquisition quadrature and candidate separation}
\label{app:acquisition_settings}

We approximate equation~(\ref{eq:nipv_acquisition}) of the main manuscript by averaging the
pointwise variance reductions at 1024 quadrature points. At $\omega=0.5$, we draw
512 uniformly distributed scrambled Sobol points and sample 512 more
without replacement from a separate pool of 2048 scrambled Sobol points.
The sampling weights are the gradient norms of the log-threshold
posterior mean with respect to the normalized coordinates. If these
weights are nonfinite or too small to normalize reliably, we draw the
remaining points uniformly.

The acquisition candidate pool is separate from the quadrature sets.
It comprises 4096 scrambled Sobol points, the domain corners, and the
edge midpoints. We filter candidates against attempted and pending
locations and against each location as it is selected. We enforce a
minimum Euclidean distance of $0.01$ in $\modeldomain$. To discourage
redundant sampling under the fitted GP, we prefer a minimum distance of
$0.15$ after dividing each normalized coordinate by its fitted length
scale, with the scales clipped to $[0.05,1]$. At each filtering step, we
use the $0.01$ minimum alone if the fitted length scales are unavailable
or the preferred distance would leave no candidates.

\subsection{Verification and selection of initial brackets}
\label{app:bracket_implementation}

For the endpoint proposals in Section~\ref{subsec:surrogate_informed_bracketing} of the main manuscript, the
worker tests the proposed upper endpoint first. If
$\mathcal{I}(A_{v,\mathrm{GP}}^+;\paramset)=0$, it uses that amplitude
as the verified lower endpoint and tests $A_v^{\max}$ as the upper
endpoint. If the global upper endpoint also fails to ignite, the worker
reports that no threshold was found. Otherwise, it bisects the verified
bracket without testing the original lower proposal.

If the proposed upper endpoint ignites, the worker tests the proposed
lower endpoint unless it is already the global lower bound. If
$\mathcal{I}(A_{v,\mathrm{GP}}^-;\paramset)=1$, it uses that amplitude
as the upper endpoint and sets the lower endpoint to
$A_v^{\min}=0$, which cannot ignite and requires no simulation. Bisection
begins once the bracket satisfies equation~(\ref{eq:verified_threshold_bracket}) of the main manuscript.

Before dispatching an informed \Async search, the coordinator estimates
both costs by counting
endpoint checks and bisection trials as if the threshold were the
posterior median $\exp(\mu_n(\paramset))$. Let $I$ and $N$ count the
predicted igniting and non-igniting trials, respectively. The coordinator
chooses the bracket with the smaller cost $I+\varrho N$, where $\varrho$
is the ratio of wall times for non-igniting and igniting trials. We use
$\varrho=0.02$ for the radial problem and $0.16$ for the wave segment. The choices in our runs remain
unchanged up to $\varrho=0.4$, covering the ratios with early-out in
\cref{tab:early_out}. We do not perform this cost comparison under \Sync{},
for which the first GP fit uses the complete initial design. By the time
the advisor had fitted the GP to that many thresholds under \Async{},
the coordinator accepted 97--100\% of the proposals in our runs.

\subsection{Scheduling and actor implementation}
\label{app:scheduling_implementation}

When several workers are idle under \Async{}, the advisor proposes
locations by successive maximization of the acquisition function
(equation~(\ref{eq:adaptive_selection}) of the main manuscript).
For a proposal with a positive predicted reduction in integrated
posterior variance, it keeps the shortest prefix yielding at least
a fraction $\zeta=0.9$ of that reduction. The advisor also checks whether
the bounds in Section~\ref{subsubsec:readiness_diagnostics} of the main manuscript on relative posterior
interval half-widths would be met with fewer new observations. With
hyperparameters fixed, it forecasts these half-widths conditional on
hypothetical observations at all pending locations and the first $k$
proposed locations. If the forecast maximum and RMS meet the bounds,
it keeps at most the smallest qualifying prefix. Neither limit applies
to the first adaptive decision, when the coordinator assigns searches
to all idle workers. Workers left idle after a later reduction receive
work at a subsequent decision. In the final runs,
713 of the 715 \Async decisions after the first requested just one
location.

For every \Sync fit, the coordinator asks the advisor to reconsider the
coordinates and input warp. Under \Async{},
it asks the advisor to retain the representation while refitting the
hyperparameters until at least ten additional thresholds are available.
The coordinator also requests a new choice of representation at 8
thresholds for LOO-based coordinate selection, at 16 to compare warped
and unwarped models, and in any final refit.

The actor implementation lets the coordinator update its scheduling
decisions independently of MPI execution within a simulation. A node
actor creates workers when its node connects, so the worker count
could change during a run, although the experiments use fixed layouts.
A worker runs the solver as a separate executable in a separate process
group for each simulation. Its cancellation actor remains responsive
while the worker waits for the solver, so a stop request can interrupt
the running simulation. A solver failure is reported as a failed search.
On cancellation, the worker returns any admissible verified bracket
(Section~\ref{subsubsec:termination} of the main manuscript). In either case, other searches can
continue. The actors exchange only a few small messages per search,
whereas the searches themselves take seconds to hours.

An MPI scheduler could launch separate jobs, create processes
dynamically, or run a library version of the solver on fixed
subcommunicators. The last option would require a failure-handling
policy for the shared MPI job. Each alternative would also need a way
to handle cancellation requests while a solver is running.

\subsection{Probe dispatch and promotion}
\label{app:probe_implementation}

The prospective error and the conditions for stopping and archiving a
probe set are defined in Section~\ref{subsubsec:probe_certified_stopping} of the main manuscript. The
coordinator applies those rules at barriers under \Sync{} and as
searches finish under \Async{}.

Under \Sync{}, the coordinator requests a refit at each batch barrier.
If the fit is ready and the set needs more eligible probes, the
coordinator requests only the missing probes, up to $W$ and the
remaining search budget. Any unused workers wait until that batch
finishes. If the fit is not
ready, the coordinator requests an ordinary adaptive batch. If an
incomplete set already exceeds the RMS target, the coordinator keeps
that set and resumes ordinary adaptive sampling until the search budget
is exhausted, even if later fits are ready.

Under \Async{}, the coordinator checks after each fit whether to dispatch
probes. With a ready fit, it assigns probes to available workers until
six eligible probes are complete or running. It then pauses dispatch
while active searches continue. As probes finish, their errors enter
the test before any refit. While the set remains incomplete, each valid
threshold returned triggers a refit. If the fit ceases to be ready,
ordinary adaptive sampling resumes and probes already eligible retain
that status.

The coordinator can also dispatch probes early when the LOO bounds
hold and the posterior half-width bounds are still unmet. Holding the
fitted hyperparameters fixed, the advisor conditions the posterior
covariance on hypothetical observations at pending locations, using the
update underlying equation~(\ref{eq:nipv_integrand}) of the main manuscript. It forecasts the
maximum and RMS relative half-widths using equation~(\ref{eq:relative_posterior_width}) of the main
manuscript. If both
forecasts meet their bounds, the coordinator may dispatch up to six
early probes per set. These probes are initially ineligible. When a
ready fit is available, the coordinator can make a still-running probe
eligible by replacing its initial prediction with one from the ready
fit. The replacement prediction obtained by promotion is fixed
for the stopping test. Archiving an unsuccessful set resets the
six-probe allowance. No
probes are promoted under \Sync{}, where all current searches finish
before the next fit. The admission and promotion records confirm that
every prediction used in the test preceded its threshold.

\subsection{Work limits and finalization}
\label{app:finalization}

The search budget and GP-update limit in \cref{tab:stopping_configuration}
apply to both policies. An update follows a completed batch under \Sync
or a search completion under \Async. Thus, the number of updates is bounded
by the number of admitted searches plus one. The GP-update limits exceed
this bound for both search budgets, so the search budget is the operative
limit and the update limit is a safeguard. The largest numbers of GP
updates were 12 under \Sync and 51 under \Async.

When a final refit is needed under \Async{}, its time is included in the
measured wall time. Section~\ref{subsubsec:termination} of the main manuscript specifies which
completed searches and coarse estimates enter the fit.

\section{Additional numerical results}
\label{app:additional_results}

The following results give the detailed comparisons underlying the
surface validation, sampling, and timing results in Section~\ref{sec:results} of the
main manuscript.

\subsection{Validation accuracy and differences between surfaces}
\label{app:additional_accuracy}

\begin{figure*}[!htbp]
\centering
\subfloat[Radial\label{fig:run_accuracy_a}]{\includegraphics[width=\textwidth]{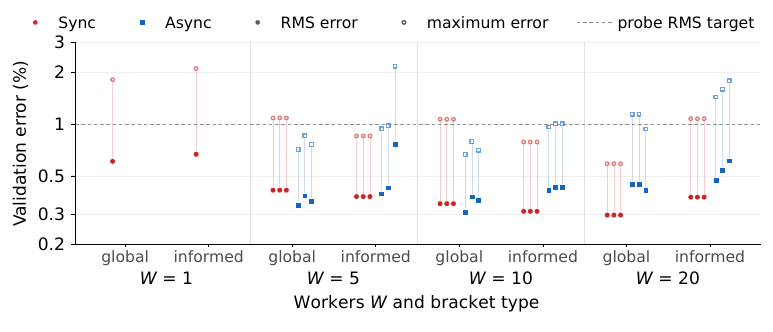}}\\
\subfloat[Wave segment\label{fig:run_accuracy_b}]{\includegraphics[width=\textwidth]{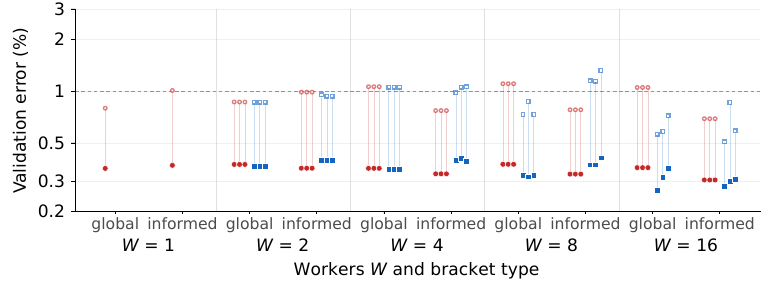}}
\caption{Validation accuracy of the 88 runs in Section~\ref{subsec:surface_accuracy} of the main manuscript,
with the relative RMS and maximum absolute
relative errors at the 24 validation points by worker count $W$ and bracket
type. Repeats are drawn side by side, and a thin line joins the RMS and maximum
error of each run. Repeats of a \Sync configuration coincide because they
produce identical surfaces. $W=1$ denotes the sequential \Sync baseline.
The dashed line marks the $1\%$ probe RMS stopping target for comparison
with the held-out RMS errors (Section~\ref{subsubsec:probe_certified_stopping} of the main manuscript).}
\label{fig:run_accuracy}
\end{figure*}

\Cref{fig:run_accuracy} distinguishes RMS from maximum absolute relative
error across the 88 principal runs, including the four sequential baselines
and excluding the four additional eight-node layout tests. For
the runs illustrated in Fig.~\ref{fig:threshold_surfaces} of the main manuscript, the radial
\Sync and \Async RMS errors are $0.30\%$ and $0.45\%$, and their maximum
absolute relative errors are $0.59\%$ and $1.14\%$, respectively. The
wave-segment RMS errors are $0.36\%$ and $0.27\%$, and the maxima are
$1.05\%$ and $0.56\%$, respectively. Both maxima above $1\%$ occur at
small stimulus extents, where the reconstructed thresholds vary most
rapidly.

Over the parallel runs, the mean maximum absolute relative errors
under \Sync and \Async are $0.91\%$ and $1.09\%$ for the radial
problem and $0.91\%$ and $0.89\%$ for the wave segment
(\cref{fig:run_accuracy_a,fig:run_accuracy_b}). The radial \Async-informed
configuration at $W=5$ shows the widest spread in RMS error across repeats,
from $0.39\%$ to $0.77\%$. In the sequential baselines, the
radial RMS errors with global and informed brackets are $0.61\%$ and
$0.67\%$ with 31 samples, and the wave-segment errors are $0.36\%$
and $0.37\%$ with 27 samples.

On the prediction grids for the runs illustrated in Fig.~\ref{fig:threshold_surfaces} of the
main manuscript, we divide the absolute difference between the \Sync
and \Async posterior medians by the \Async median at each location.
The largest relative differences occur near the domain edges at
small stimulus extent and large $\gamma$, reaching $2.6\%$ for the
radial problem and $5.3\%$ for the wave segment. At their respective
locations, the \Sync pointwise $95\%$ posterior interval half-widths
are $4.7\%$ and $8.1\%$ of the \Sync medians. Comparing both
quantities in amplitude units, the half-width exceeds the absolute
difference at each of those locations. Within the central $80\%$ of
the logarithmic extent and linear $\gamma$ coordinate ranges, the
relative differences are at most $0.64\%$ for the radial problem and
$0.94\%$ for the wave segment. These are descriptive comparisons of
point predictions and fitted uncertainty intervals. They do not test
agreement between the policies.

\subsection{Matched-count and final-fit comparisons}
\label{app:additional_sampling}

Every common-model refit in Section~\ref{subsec:sampling_efficiency} of the main manuscript uses
logarithmic extent, linear $\gamma$, log-threshold responses, a
Mat\'ern-$5/2$ ARD kernel, fixed observation variances given by
equation~(\ref{eq:gp_observation_noise}) of the main manuscript, and no input warp. The 24
validation locations are fixed. The production GP fits select an
input warp, which also affects acquisition. The two adaptive policies
start from the same 20 radial or 16 wave-segment locations. Each
non-adaptive design starts with the four corners and four edge
midpoints of the normalized $(\log\modelparam,\gamma)$ domain. The
remaining locations maximize the minimum Euclidean distance to the
existing design over a fixed 4096-point Halton pool. The complete
sequence is specified before fitting or computing thresholds, with
adaptive acquisition and probe stopping disabled. We use a single
48-location radial sequence and two 40-location wave-segment
sequences. The latter share the eight boundary locations and use
Halton bases $(2,3)$ and $(3,5)$ for the respective interior pools.
The second wave-segment sequence tests whether the close agreement
with the adaptive results depends on the candidate pool.

For the radial problem at $n=40$, RMS errors for \Sync, mean \Async,
and space filling are $0.51\%$, $0.95\%$, and $1.52\%$, respectively.
At $n=46$ they are $0.53\%$, $0.58\%$, and $1.49\%$.
Over $n=30$--$46$, the space-filling error exceeds the \Sync error by
1.0--4.3 percentage points (2.8--8.5 times the \Sync error) and
the mean \Async error by 0.2--3.4 percentage points (1.1--3.3
times the mean \Async error). At $n=25$, the \Async error is $6.2\%$,
compared with $5.1\%$ for space filling. The early \Async adaptive
locations are selected from fits with only 3--11 thresholds,
which may help explain the slower initial improvement. The selection
of the first \Sync adaptive locations uses the complete initial design.

The eight small-radius locations account for 84--96\% of the radial
space-filling squared relative error over $n=30$--$46$. At those
locations, its RMS error exceeds $2.5\%$ at every count, while the
\Sync error stays below $0.85\%$ from $n=28$ onward. At the other
16 locations, the space-filling error exceeds both adaptive means
only for $n=27$--$36$ after the initial design. The steepest
proportional decreases in the \Sync, mean \Async, and space-filling
curves occur at $n=24$, 29, and 31, respectively. At those counts,
each corresponding design adds a location closer than any previous
sample to the validation point at $R=2.13$, $\gamma=0.0095$, the
location with the largest absolute relative error in its preceding fit.

For the wave segment, the common-model refit to the 16 initial-design
observations gives an RMS error of $1.54\%$. At $n=24$ the errors are
$0.36\%$ for \Sync and $0.39\%$ on average for \Async, compared with
$0.34\%$ and $0.39\%$ for the space-filling designs. At $n=38$ the
corresponding errors are $0.32\%$, $0.34\%$, $0.25\%$, and $0.28\%$.
Across $n=24$--$38$, the adaptive means range from $0.32\%$ to
$0.40\%$, at most 0.12 percentage points above the better space-filling
design. Across the 14 validation locations spanning the domain, both
space-filling designs have lower errors than every adaptive run at
every common count from $n=32$ onward. At the 10 additional small-extent
locations, the ordering depends on the sample count.

For the radial comparison at $n=40$, the upper bounds on the mean
relative RMS errors under \Sync and \Async are $0.82\%$ and $1.22\%$,
respectively, below the space-filling lower bound of $1.31\%$. The
bounds overlap for two of the three individual \Async runs. The
shared-reference draws in Section~\ref{subsec:sampling_efficiency} of the main manuscript use
uniform values within the validation brackets and the same reference
set across designs in each draw. These results assess sensitivity to
the validation brackets alone.

For the final radial fits at $W=20$, \Sync reaches $0.30\%$ RMS error
with 46 converged thresholds and \Async reaches $0.41$--$0.45\%$ with
51--54. All 18 radial global-bracket runs at $W=5$, 10, and 20
reach $0.30$--$0.45\%$ with 31--54 samples, compared with $0.77\%$
for the 48-location space-filling fit. The final wave-segment fits
at $W=16$ reach $0.36\%$ under \Sync and $0.27$--$0.36\%$ under
\Async, with 36--38 converged thresholds, compared with $0.33\%$
and $0.37\%$ for the 40-location space-filling fits. The wave-segment
space-filling errors at 40 locations are $0.26\%$ and $0.29\%$
with the common unwarped GP specification.

\subsection{Early termination, simulation cost, and crossing delays}
\label{app:additional_cost}

The radial tests in Section~\ref{subsec:search_cost} of the main manuscript include 222
non-igniting trials for the non-ignition criterion and 1{,}689 igniting
trials for the propagation criterion. In the latter tests, with the
detector recording diagnostics only, excitation in non-igniting trials
extends at most 4.6 units past the stimulus radius before the non-ignition
criterion is met, short of the detector at $R+40$. The wave-segment
comparison includes 141 non-igniting and 173 igniting trials.
\Cref{tab:early_out} gives median early termination times and mean wall
times by outcome. The radial ratio of mean igniting to mean non-igniting
simulation time is 1.8 without early-out, 54 with only the non-ignition
criterion enabled, and 2.5 with both early-out criteria enabled. For the
wave segment the ratio increases from 4.7 to 5.5 with both criteria enabled.

In the radial \Sync comparison with ten workers and informed brackets,
enabling only the non-ignition criterion reduces wall time from 106 to
85~min, with the same locations and thresholds. Across the six radial
\Sync configurations in Table~\ref{tab:radial_results} of the main manuscript, enabling the
propagation criterion alongside the non-ignition criterion reduces mean
wall time by factors of 16.8--18.5.

All 15{,}547 final radial simulations terminate by $t=193$, before
$T_R>2500$. None of the non-igniting simulations reaches the detector.
Only two of the 15{,}916 final wave-segment simulations reach $T=180$
without meeting either early-out criterion. Both use the
same trial parameters and amplitudes $0.3\%$ below the computed
threshold. Their excitation persists for more than 100 time units
before collapsing and being classified as non-igniting by the oracle.
Separate least-squares fits of crossing time against the base-ten logarithm
of relative distance from the threshold, for positive relative
distances below one, give about 18 and 10 additional time units per
tenfold reduction for the radial and wave-segment problems,
respectively. These slopes are separate from the median crossing
times reported in Section~\ref{subsec:search_cost} of the main manuscript.

\subsection{Parallel timings and wave-segment resource layouts}
\label{app:additional_parallel}

The radial sequential baselines take 35.3~min with global brackets
and 27.6~min with informed brackets. At 20 workers, the measured
speedups relative to the respective baselines are 6.7--8.6, giving
parallel efficiencies of 0.34--0.43 based on the number of worker
cores.
The wave-segment sequential baselines use one 32-rank worker and take
21.0~h with global brackets and 16.0~h with informed brackets.
Runs with 16 workers on eight nodes are 3.2--3.6 times faster under
\Sync and 5.5--5.7 times faster under \Async, with speedup divided by
the number of nodes of 0.40--0.45 and 0.69--0.71, respectively.
These comparisons use end-to-end time to the stopping criterion,
with one core per radial worker. They allow changes in the number
of threshold searches and, for the wave segment, ranks per search.

For the radial \Sync runs, the busy fraction falls from 0.80--0.86
at $W=5$ to 0.60--0.64 at $W=20$. For the wave segment it falls from
0.94--0.95 at $W=2$ to 0.49--0.52 at $W=16$. The \Async ranges across
worker counts are 0.83--0.95 and 0.83--1.00 for the radial and
wave-segment problems, respectively (Tables~\ref{tab:radial_results} and~\ref{tab:wave_results} of the main manuscript).
The illustrated wave-segment
\Sync run at $W=16$ completes the initial design, one adaptive
batch, and one probe-only batch. The sum of the slowest search
times in the three phases agrees with the total run time within
$1\%$. With two 16-rank workers per node, doubling the allocation
from four to eight nodes shortens wave-segment \Sync by only $2\%$
with global brackets and $12\%$ with informed brackets.

In the global-bracket runs shown in Fig.~\ref{fig:time_to_accuracy} of the main manuscript,
the first radial GP fit is available after 121~s under \Sync and
66~s under \Async. The corresponding times for the wave segment are
2.87~h and 0.94~h. In the illustrated radial runs, $0.5\%$ relative
RMS error is first attained at 217~s under \Async and 228~s under
\Sync. In the wave-segment example, \Async first reaches $1\%$
after 1.96~h and $0.5\%$ after 2.59~h, whereas \Sync reaches both
at 4.84~h. Across the three \Async repeats, the radial fits first
attain $0.5\%$ after 174--217~s and the wave-segment fits after
2.6--2.9~h. The one wave-segment repeat that rises above $0.5\%$
after first attaining it reaches $0.51\%$ for four fits and
finishes at $0.36\%$ RMS error.

At two and four workers for the wave segment, the reductions in
mean \Async wall time relative to \Sync are $6.3\%$ and $21.0\%$
with global brackets and $20.5\%$ and $25.0\%$ in the
informed-bracket configurations.

\begin{figure*}[!htbp]
\centering
\subfloat[Single-simulation scaling\label{fig:layout_choice_a}]{\includegraphics[width=0.49\textwidth]{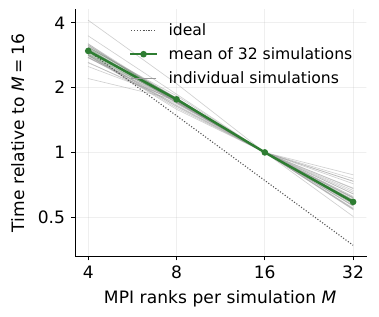}}\hfill
\subfloat[Locations returned\label{fig:layout_choice_b}]{\includegraphics[width=0.49\textwidth]{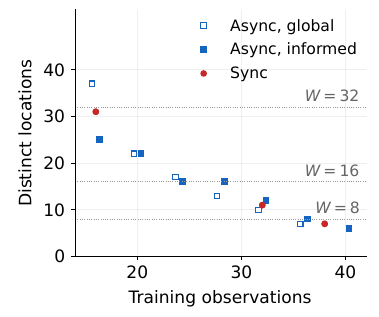}}
\caption{Measurements for the wave-segment layout. (a)~Wall time of 32 randomly
drawn production simulations on a fully loaded node relative to 16 ranks, on
logarithmic axes, with individual timings (thin lines), their time-weighted mean, a $95\%$
bootstrap band, and ideal scaling from four ranks (dotted). (b)~Distinct
locations returned by the advisor on a request for 64 locations, plotted
against the training-observation count for the first repeat of each of
the four configurations with $W=16$. We used saved training data at every
fourth count for \Async and at every \Sync fit. The two \Sync runs coincide,
and \Async points are offset slightly for visibility. Horizontal lines mark
$W=8$, 16, and 32 workers, corresponding to $M=32$, 16, and 8 ranks per
simulation on eight nodes.
A point below a line indicates that the request returned fewer eligible
locations than that number of workers.}
\label{fig:layout_choice}
\end{figure*}

Pilot measurements used to choose the production rank allocation
showed decreasing parallel efficiency with more ranks per simulation and
fewer returned acquisition locations later in reconstruction. The
follow-up measurements use the production solver and saved training
data. In the 32 production simulations sampled for the solver benchmark,
parallel efficiency relative to four ranks is $84\%$, $74\%$, and $63\%$ at
8, 16, and 32 ranks, respectively (\cref{fig:layout_choice_a}). At 28
training observations, a request for 64 locations returned 13--16
locations for the two \Async{} configurations. At the common observation
counts of 16 and 32, the numbers of returned locations were similar
under both policies (\cref{fig:layout_choice_b}). Eight
ranks per simulation would permit up to 32 workers on eight nodes,
while 32 ranks per simulation would permit only one worker on one
node.

To estimate alternative layouts, we rescale measured wall times
assuming that changing the ranks per simulation multiplies each
simulation time by the same factor and preserves decision order. We extrapolate
linearly in log wall time versus log worker count for the
unmeasured 16-rank counts $W=1$ and $W=32$. The approximation
neglects the wave-segment advisor time, which is at most $0.7\%$ of
wall time. Using the solver scaling in \cref{fig:layout_choice_a},
the predicted times for two 16-rank workers per node are within
$3.5\%$ and $5\%$ of the shortest predicted times on two and four
nodes, respectively, for both policies and bracket types. On one
node the predicted gap is at most $15\%$. The measured single-worker
32-rank baselines take $4.6$--$4.9\%$ longer than \Sync with two
16-rank workers. On eight nodes the model favours one 32-rank worker
per node. The measured single-run times at that allocation agree
with predictions to within about $3\%$, except for \Async-global,
for which the discrepancy is $9\%$.

\section{Supplementary tables}

\begin{table}[htbp]
\caption{Initialization, readiness, and stopping settings for the radial and
wave-segment experiments. LOO denotes leave-one-out.}
\label{tab:stopping_configuration}
\centering
\small
\begin{tabular}{lcc}
\toprule
Setting & Radial & Wave segment\\
\midrule
\multicolumn{3}{l}{\textit{Initialization and limits}}\\
Initial design $n_0$ & 20 & 16\\
Search budget & 80 & 64\\
GP-update limit (\Sync / \Async) & 100 / 200 & 100 / 200\\
\midrule
\multicolumn{3}{l}{\textit{Readiness}}\\
\shortstack[l]{Relative posterior interval\\half-width bounds $(U_{\max},U_{\mathrm{RMS}})$}
 & $(0.10,0.03)$ & $(0.10,0.03)$\\
LOO residual bounds $(L_{\max},L_{\mathrm{RMS}})$ & $(0.12,0.035)$ & $(0.12,0.035)$\\
\midrule
\multicolumn{3}{l}{\textit{Probe stopping test}}\\
Eligible completed probes per set & $\geq6$ & $\geq6$\\
Relative probe RMS error $E_{\mathrm{probe}}$ & $\leq0.01$ (1\%) & $\leq0.01$ (1\%)\\
Archived sets allowed & 2 & 2\\
Probe sequence & Halton (2, 3) & Halton (2, 3)\\
\bottomrule
\end{tabular}
\end{table}

\clearpage
\begin{table}[htbp]
\caption{Effect of early termination on PDE simulations. The table gives
mean wall times for paired simulations and the median value of the model
time $t$ at early termination. Each radial row compares runs with the named criterion
disabled and enabled for early-out. In the radial propagation comparison,
the non-ignition criterion remains enabled in both runs. The wave-segment
rows compare runs without early-out and runs with both early-out criteria
enabled. The prescribed final times are $T_R>2500$ for the radial problem
and $T=180$ for the wave segment. All paired classifications agreed.}
\label{tab:early_out}
\centering
\small
\begin{tabular}{@{}llcccc@{}}
\toprule
Problem & Criterion & Trials & Without (s) & With (s) & Median model time $t$\\
\midrule
Radial & Non-ignition & 222 & 122.2 & 4.0 & 41.7\\
       & Propagation & 1689 & 216.9 & 9.9 & 110.4\\
\midrule
Wave segment & Non-ignition & 141 & 302.0 & 118.5 & 50.0\\
             & Propagation & 173 & 1431.5 & 649.3 & 131.0\\
\bottomrule
\end{tabular}
\end{table}

\clearpage
\section{Supplementary figures}

\clearpage

\end{document}